\documentclass[11pt,a4paper]{article}
\usepackage{jheppub}
\usepackage{amsmath,amsthm,amssymb}
\usepackage{comment}
\usepackage[utf8]{inputenc}
\usepackage[T1]{fontenc}
\usepackage[dvipsnames,svgnames,x11names]{xcolor}
 
\usepackage{tikz}
 
\usepackage[mathscr]{eucal}
\usepackage{mathtools}
\usepackage{lie-hasse}
\usepackage{longtable}
\DeclareMathAlphabet{\mathbbold}{U}{bbold}{m}{n}
\usepackage{hyperref}
\hypersetup{
    colorlinks=true,                 % false: boxed links; true: colored links
    linkcolor=black,%SeaGreen,                 % color of internal links (change box color with linkbordercolor)
    linktoc=all,                     % link over complete toc entries
    citecolor=blue,%SeaGreen,                 % color of links to bibliography
    filecolor=pink,                  % color of file links
    urlcolor=blue                 % color of external links
}
\theoremstyle{plain}

\numberwithin{theorem}{section}

\theoremstyle{definition}

\DeclareMathOperator{\Tr}{Tr}

\newif\ifProofReview
\ProofReviewtrue
\DeclareRobustCommand{\ProofMark}[1]{\ifProofReview\textsuperscript{\normalfont\sffamily\bfseries\color{Maroon}[#1]}\fi}
\ifProofReview\emergencystretch=2em\fi

\begin{document}
\title{Non-perturbative constraints on BPS lifting \\ in \(\mathcal N=4\) super Yang–Mills theory}

\author[a]{Tanay Kibe,}
\author[b,c,d]{Sam van Leuven}
\author[b]{and Kayleigh Mathieson}

\affiliation[a]{Instituto Balseiro, Centro 
At{\'o}mico Bariloche, S.C. de Bariloche, 8400, 
R{\'i}o Negro, Argentina}
\affiliation[b]{Mandelstam Institute for Theoretical Physics, School of Physics, University of the Witwatersrand, Johannesburg 2050, South Africa
}
\affiliation[c]{DSI-NRF center of Excellence in Mathematical and Statistical Sciences (CoE-MaSS),  South Africa}
\affiliation[d]{National Institute for Theoretical and Computational Sciences (NITheCS), Gauteng, South Africa}

\emailAdd{tanay.kibe@ib.edu.ar}
\emailAdd{sam.vanleuven@wits.ac.za}
\emailAdd{kayleigh.mathieson.wits@gmail.com}

\date{\today}

\abstract{
We study which $1/16$-BPS states can lift together in four-dimensional ${\mathcal N=4}$ super Yang--Mills theory with a classical gauge group of finite rank.
We show that, to all orders in perturbation theory, a lifting pair in the multi-trace sector must have a fortuitous source and a non-Coulomb target.
Our main result is that, under suitable assumptions on the weak-coupling limit, these restrictions extend to the classical limits of non-perturbative lifting pairs.
To establish this result, we study the BPS cohomology directly at finite coupling.
Using the operator product expansion, we construct a quantum product that gives a closed continuation of every classical multi-graviton.
We further prove that multiplying any closed multi-trace operator by a sufficiently high power of a scalar discriminant makes it cohomologous to a multi-graviton.
This allows us to construct a quantum Cartan restriction and show that every lifting target is non-Coulomb at any finite coupling, independently of whether it admits a classical limit.
In particular, Coulomb-visible multi-gravitons remain protected at every finite coupling.
Combining our restrictions with existing classical cohomology computations, we establish non-perturbative protection near weak coupling of the threshold $SU(2)$ fortuitous class and a non-Coulomb $SU(3)$ BMN monotone.
Under an additional analyticity assumption, this protection extends to every finite coupling.
}

\maketitle

\newpage

\section{Introduction}\label{sec:intro}

A central challenge in AdS/CFT is to identify the individual BPS states of four-dimensional $\mathcal N=4$ super Yang--Mills theory that account for the entropy of supersymmetric black holes in AdS$_5$ \cite{Maldacena:1997re,Gubser:1998bc,Witten:1998qj,Gutowski:2004ez,Kunduri:2006ek}.
The gauge theory gives us direct access to BPS states at weak coupling, while the semi-classical black hole description applies at strong 't~Hooft coupling and large $N$.
The superconformal index connects these regimes.
It is computed at weak coupling and reproduces the black hole entropy at large $N$ and suitable complex chemical potentials \cite{Hosseini:2017mds,Cabo-Bizet:2018ehj,Choi:2018hmj,Benini:2018ywd}, with further evidence from finite-$N$ index coefficients \cite{Murthy:2020scj,Agarwal:2020zwm}.
Since the index counts $1/16$-BPS states with signs \cite{Kinney:2005ej,Romelsberger:2005eg,vanLeuven:2025gwr}, two states can leave the BPS spectrum together without changing this agreement.
Identifying individual black hole microstates therefore requires knowing which weak-coupling states remain BPS at strong coupling.

Individual BPS states are described by the cohomology of a nilpotent supercharge $\mathcal Q$, whose classes are closed local operators modulo exact ones \cite{Grant:2008sk,Chang:2013fba}.
Classically, one can distinguish two kinds of classes by varying the gauge-group rank \cite{Chang:2024zqi}.
A \emph{monotone} class admits a representative that remains closed at all sufficiently large ranks, while a \emph{fortuitous} class is only closed due to trace relations at particular ranks.
In the multi-trace sector, the monotones are generated by single gravitons in the protected multiplets of half-BPS scalar operators \cite{Chang:2013fba,Chang:2026bil}.
Their multi-particle states are too few to account for the black hole entropy.
Fortuitous classes are therefore the candidates for the missing microstates \cite{Chang:2024zqi}, and explicit examples now range from the first $SU(2)$ state to infinite families and BMN classes for every $SU(N)$ with $N\geq3$ \cite{Chang:2022mjp,Choi:2022caq,Choi:2023znd,Choi:2023vdm,deMelloKoch:2024pcs,Gaikwad:2025ugk,deMelloKoch:2026BMNEveryN,deMelloKoch:2026cvn}.\footnote{For the near-BPS spectrum around the first fortuitous state, see \cite{Chang:2023decoding,Budzik:2023vtr}.
Related work explores gauge-invariant operators and their relations at finite rank \cite{Lee:2023iil,deMelloKoch:2025ngs,deMelloKoch:2025cec,deMelloKoch:2025qeq,deMelloKoch:2025rkw,Caputa:2025ikn,deMelloKoch:2025eqt,Eleftheriou:2026yct,Budzik:2026lky}, BPS dynamics and heavy-state observables \cite{Chen:2024BPSChaos,Johnson:2026plw,Chen:2026vml,Belin:2026ssc,Chen:2026brc}, and fortuity in other theories \cite{Chang:2024lxt,Chang:2025rqy,Hughes:2025car,Chen:2025sum,Kim:2025vup,Chang:2025wgo,Belin:2025ABJM,Choi:2025pqr,Behan:2025ABJM,Fliss:2026rad,Giusto:2026rpl,Chryssanthacopoulos:2026mni,Belin:2026vfd,Behan:2026ABJM,Komatsu:2026ano,Choi:2026faq,Chae:2026vgn,Berkooz:2026dbd}.}

The cohomology of the classical interacting supercharge gives the states that remain BPS at one loop in the dilatation operator.
It was long conjectured that all these states survive at finite coupling \cite{Kinney:2005ej,Grant:2008sk,Chang:2013fba,Chang:2022mjp}.
Evidence from classical cohomology and S-duality challenged this conjecture \cite{Gadde:2025yoa,Chang:2025mqp}, and explicit pairs of states have since been shown to lift at the first quantum correction to the supercharge \cite{Choi:2025bhi,Kim:2026rnx} and at higher orders \cite{Li:2026eub}.\footnote{For a non-renormalization result in the $(0+1)$-dimensional BMN matrix model, see \cite{Chang:2026ccg,Colin-Ellerin:2026eta}.}

Given that some states do lift, we would like to understand which states can lift together.
In particular, a state that survives to all orders in perturbation theory could still lift non-perturbatively.
Our main results concern general restrictions on lifting pairs that apply even in the latter case.

When two states lift, the \emph{source} ceases to be closed and the \emph{target} becomes exact.
To state our restrictions, recall that classically we restrict an operator to the Cartan by setting all off-diagonal letters to zero.
If the resulting polynomial vanishes, we call the class \emph{non-Coulomb}.
We construct a quantum analogue of this restriction and show that every lifting target is non-Coulomb at any fixed finite coupling.
Under suitable assumptions on the weak-coupling limit, we further show that the classical limit of the source must be \emph{fortuitous} and that of the target must be \emph{non-Coulomb}.
It is worth keeping in mind here that a monotone class can vanish on the Cartan and a fortuitous class can have non-zero Cartan restriction.\footnote{Examples of non-Coulomb monotones in orthogonal and unitary theories are discussed in \cite{Chang:2025mqp,Choi:2025pqr,Kibe:2026qid,Kim:2026bhc,Fortuity:2026summary,Li:2026eub}.
For earlier work on powers of the gaugino bilinear, see \cite{Cachazo:2002ry,Witten:2003ye,Etingof:2003dd,Etingof:2003fy}.
Examples of Coulomb fortuitous classes appear in \cite{Gadde:2025yoa,Kibe:2026qid,Li:2026eub,Miao:2026zyl}.}

In our earlier work \cite{Kibe:2026qid}, we established these restrictions on sources and targets at the first quantum order.
Here we first extend both restrictions to all orders in perturbation theory before turning to the non-perturbative argument.
While this manuscript was in preparation, version~2 of \cite{Li:2026eub} also established the all-order perturbative restriction on targets using the classical discriminant identity of \cite{Kibe:2026qid}.
Throughout, we work in the multi-trace sectors of $SU(N)$, $SO(N)$ and $USp(2N)$.\footnote{For $SO(2N)$ we restrict to traces, excluding the additional Pfaffian-type invariants.
For comparisons across ranks that include baryonic and Pfaffian families, see \cite{Choi:2026faq,Miao:2026zyl}.}

To understand the restriction on sources, consider what becomes of a classical product of gravitons.
Quantum corrections modify the action of the supercharge on ordinary products of trace operators \cite{Budzik:2023xbr,Budzik:2025zvu}.
At fixed finite coupling, the regular part of the operator product expansion gives a quantum product for which the exact supercharge obeys the graded Leibniz rule, extending the perturbative construction of \cite{Li:2026eub} based on \cite{Budzik:2023xbr,Gaiotto:2024gii}.\footnote{This OPE approach was inspired by Chi-Ming Chang's talk \href{https://indico.global/event/16359/contributions/145410/}{\emph{Fortuity and Quantum Corrections to $Q$-cohomology}} at the LITP Workshop on Quantum Black Holes, University of Michigan, 6 March 2026.}
Taking quantum products of protected single gravitons then gives a closed continuation of every classical multi-graviton, and hence of every monotone in the multi-trace sector.
A lifting source, however, can be chosen orthogonal to all closed states.
Assuming continuity of the representatives and their radial inner products, this excludes every non-zero monotone as the classical limit of a lifting source.
The source must therefore have a fortuitous classical limit.

To constrain lifting targets, we return to the classical Cartan construction of \cite{Kibe:2026qid}.
There, allowing division by differences of the eigenvalues of one scalar made it possible to reconstruct the individual Cartan letters from gravitons.
At finite coupling, we similarly construct \emph{quantum Cartan variables} from protected gravitons.
Evaluating the classical Cartan formula of a graviton on these variables recovers its finite-coupling cohomology class.
An interesting consequence of this construction is that certain single gravitons can themselves be factorized in cohomology.
Once we allow inverse powers of the scalar discriminant, they can be written as sums of quantum products of multi-graviton factors of strictly lower grading.

This factorization plays a key role in extending the classical dressing identity of \cite{Kibe:2026qid} to finite coupling.
Let $\Delta_\tau$ be the protected scalar discriminant at coupling $\tau$ and let $\circ$ denote the quantum product.
We show that for every $\mathcal Q_\tau$-closed multi-trace operator $F_\tau$, there is an integer $k\geq0$ and a multi-graviton $G_\tau$ such that
\begin{equation}
    \Delta_\tau^{\circ k}\circ F_\tau
       =G_\tau+\mathcal Q_\tau H_\tau\,.
    \label{eq:intro-finite-dressing}
\end{equation}
Thus every multi-trace cohomology class, including those outside the multi-graviton sector, admits a multi-graviton representative after sufficient dressing by the discriminant.

The dressing identity allows us to extend the classical notion of Cartan restriction to finite coupling.
For a multi-graviton, we simply take its classical Cartan polynomial.
For a more general class, we first dress it to obtain a multi-graviton and then divide out the Cartan polynomial of the dressing.
Using a contour argument, we show that every exact multi-graviton has vanishing Cartan polynomial.
This ensures that our \emph{quantum Cartan restriction} $\rho_{C,\tau}$ depends only on the cohomology class.

Just as in the classical theory, the restriction respects products, and a class is non-Coulomb precisely when dressing it with a sufficiently high power of the discriminant makes it exact.
In particular, every Coulomb-visible multi-graviton remains protected at every finite coupling.
A lifting target, on the other hand, represents the zero class and therefore has vanishing quantum Cartan restriction,
\begin{equation}
    T_\tau=\mathcal Q_\tau\mathcal O_\tau
       \quad\Longrightarrow\quad
    \rho_{C,\tau}(T_\tau)=0\,.
    \label{eq:intro-finite-coupling-target}
\end{equation}
This holds at any finite coupling, independently of whether the lifting pair admits a weak-coupling limit.
Under our continuity assumptions, we further show that the classical limit of a lifting target also has vanishing ordinary Cartan restriction.

To illustrate the power of our general restrictions, we show how classical cohomology computations can rule out non-perturbative lifting even when states with the required partner charges exist.
The threshold fortuitous class in the $SU(2)$ BMN sector \cite{Chang:2022mjp,Choi:2022caq,Li:2026eub} is the only independent fortuitous class at its level, and we find that it is also the only independent non-Coulomb class.
For the non-Coulomb monotone in the $SU(3)$ BMN sector \cite{Kim:2026bhc,Li:2026eub}, its closed continuation already excludes it as a source, and the classical spectrum contains no fortuitous class that could lift into it.
Under our assumptions on the weak-coupling limit, both states are therefore protected against non-perturbative lifting near weak coupling.
With the additional analyticity assumption of Section~\ref{ssec:nonperturbative-lifting-problem}, their protection extends to every finite coupling.

As a further application of the dressing identity, we obtain a partial no-hair result at finite coupling.
Repeated dressing of a given class or any of its descendants by the scalar discriminant can produce only finitely many classes outside the multi-graviton sector.
For a Coulomb-visible class, sufficiently high dressings give non-zero multi-graviton classes, while for a non-Coulomb class they are exact.

The rest of this paper is organized as follows. 
Section~\ref{sec:classical-and-quantum-cohomology} introduces the lifting problem and the quantum product.
Section~\ref{sec:general-lifting-results} establishes the restrictions on lifting sources and targets, and Section~\ref{sec:discussion} applies them to the two BMN examples and to scalar dressings of descendants. 
Appendix~\ref{app-superconformal-actions} summarizes the action of the superconformal algebra on $\mathcal Q$-cohomology and derives the contour representation of the conformal supercharge used in the dressing argument.

\section{\texorpdfstring{$\mathcal Q$}{Q}-cohomology, lifting and the quantum product}
\label{sec:classical-and-quantum-cohomology}

In this section, we first fix our conventions for the classical supercharge and its cohomology in the multi-trace sector, following \cite{Grant:2008sk,Chang:2013fba}.
We then describe how a classical class can lift in perturbation theory, either as a source that fails to remain closed or as a target that becomes exact.
Once loop corrections to the supercharge are included, the ordinary product of two closed operators need not be closed.
We therefore correct the product so that the supercharge obeys the graded Leibniz rule.
Our construction applies directly at finite coupling, where a sphere integral defines the product on operator representatives and induces the quantum product on $\mathcal Q$-cohomology.
Finally, to allow for non-perturbative lifting, we consider a lifting pair at finite coupling and follow its source and target to their respective weak-coupling limits.

\subsection{The classical \texorpdfstring{$\mathcal Q$}{Q}-complex}
\label{ssec:classical-complex}

We consider the $1/16$-BPS complex associated with the supercharge $\mathcal Q=Q_-^4$ of four-dimensional $\mathcal N=4$ super Yang--Mills theory.
Its cohomology consists of closed local operators modulo exact ones.
In radial quantization, these classes are represented by states annihilated by both $\mathcal Q$ and its adjoint, which are precisely the states that saturate the BPS bound
\begin{equation}
    E\geq 2J_L^3+q_1+q_2+q_3\,.
    \label{eq:bps-bound}
\end{equation}
Here $E$ is the scaling dimension, $J_L^3$ and $J_R^3$ are the Cartan generators of $SU(2)_L\times SU(2)_R$, acting on undotted and dotted spinor indices, respectively, and $q_n$ are the $SO(6)_R$ Cartan charges normalized such that the scalar $\phi^m$ has charge $q_n=\delta_{mn}$.

The starting point for the weak-coupling calculation of the cohomology is the set of letters that saturate the BPS bound \eqref{eq:bps-bound} in the free theory \cite{Chang:2013fba}.
In our conventions, these letters are
\begin{equation}
    \phi^m=\Phi^{4m},\qquad \psi_m=-i\Psi_{m+}\,,\qquad \lambda_{\dot\alpha}=\bar\Psi^4_{\dot\alpha}\,,\qquad f=-iF_{++}\,,\qquad D_{\dot\alpha}=D_{+\dot\alpha}\,,
    \label{eq:physical-letters}
\end{equation}
where $m=1,2,3$ and $\dot\alpha=\dot1,\dot2$.
The fields and their covariant derivatives take values in the complexified gauge algebra.
We use the normalization of \cite{Chang:2013fba}, with the Yang--Mills coupling absorbed into the letters.
The classical interacting differential in these conventions is denoted by $Q_0$.
Its cohomology describes the states that remain BPS in the spectrum of the one-loop dilatation operator.

The classical relations
\begin{equation}
	[D_{\dot\alpha},D_{\dot\beta}] =\epsilon_{\dot\alpha\dot\beta}f\,, \qquad D_{\dot\alpha}\lambda^{\dot\alpha} =[\phi^m,\psi_m]
	\label{eq:gaugino-eom}
\end{equation}
allow us to retain only symmetrized derivative indices.
Using two commuting variables $z^{\dot\alpha}$, we collect these derivatives into generating fields \cite{Grant:2008sk, Chang:2013fba}
\begin{equation}
	\begin{aligned}
		X(z)&=\sum_{n\geq0}\frac{1}{n!} (z^{\dot\alpha}D_{\dot\alpha})^nX, \qquad X\in\{\phi^m,\psi_m,f\},\\
		\lambda(z)&=\sum_{n\geq0}\frac{1}{(n+1)!} (z^{\dot\alpha}D_{\dot\alpha})^n (z^{\dot\beta}\lambda_{\dot\beta})\,.
	\end{aligned}
	\label{eq:generating-fields}
\end{equation}
The gaugino index in the second line is symmetrized with the derivative indices.
In particular, $\lambda(0)=0$.
Introducing three Grassmann variables $\theta_m$ gives the fermionic Chang--Yin superfield 
\begin{equation}
	\Psi(z,\theta)=-i\left[ \lambda(z)+2\theta_m\phi^m(z) +\epsilon^{mnp}\theta_m\theta_n\psi_p(z) +4\theta_1\theta_2\theta_3f(z)\right]\,.
	\label{eq:chang-yin-superfield}
\end{equation}
With $\mathcal Z=(z,\theta)$, the $Q_0$-transformations on these fields are encoded by 
\begin{equation}
	Q_0\Psi(\mathcal Z)=\Psi(\mathcal Z)^2\,, \qquad \Psi(0)=0\,.
	\label{eq:classical-superfield-differential}
\end{equation}
The action on polynomials follows by the graded Leibniz rule.

We work in the multi-trace sectors of $SU(N)$, $SO(N)$ and $USp(2N)$ at fixed rank, and denote their corresponding space by $\mathcal A$.
Its elements are traces and products of traces of the letters in \eqref{eq:generating-fields}, with the identities of the chosen gauge group imposed. This space excludes Pfaffian-type invariants of $SO(2N)$; see \cite{Miao:2026zyl} for a recent discussion.
We write 
\begin{equation}
	\mathcal H_0=H(\mathcal A,Q_0) =\frac{\ker Q_0}{\operatorname{im}Q_0}
	\label{eq:classical-cohomology}
\end{equation}
for the $Q_0$-cohomology of $\mathcal{A}$.

\subsection{Gravitons and Cartan restriction}
\label{ssec:gravitons-and-cartan}

The single-trace graviton representatives of \cite{Chang:2013fba} take the form 
\begin{equation}
	\mathcal G_0=\left. \partial_+^{a_+}\partial_-^{a_-} \prod_{i=1}^3\partial_i^{b_i}\, \Tr\operatorname{Sym}_{\mathrm{gr}}\!\left[ (\partial_+\Psi)^{k_+}(\partial_-\Psi)^{k_-} \prod_{i=1}^3(\partial_i\Psi)^{l_i} \right]\right|_{\mathcal Z=0}\,,
	\label{eq:single-graviton-representatives}
\end{equation}
where $\partial_+=\partial/\partial z^{\dot1}$, $\partial_-=\partial/\partial z^{\dot2}$, $a_\pm,l_i\geq0$ and $b_i,k_\pm\in\{0,1\}$.
The graded symmetrization introduces a minus sign when two fermionic factors are exchanged.
The operators in \eqref{eq:single-graviton-representatives} belong to $\mathfrak{psu}(1,2|3)$ multiplets generated from half-BPS superconformal primaries of the form $\Tr Z^p$, where $Z$ is one complex scalar.
Since the superconformal multiplet of $\Tr Z^p$ is absolutely protected \cite{Dolan:2002zh}, its $\mathcal Q$-cohomology classes cannot lift as the coupling varies.
The representatives $\mathcal{G}_0$ are $Q_0$-closed, without using rank-dependent trace relations, and so are their products by the graded Leibniz rule satisfied by $Q_0$. 
Linear combinations of these products are referred to as multi-gravitons.

Before finite-rank trace relations are imposed, the multi-trace cohomology is spanned by multi-gravitons \cite{Chang:2013fba,Chang:2026bil}.
For the orthogonal and symplectic families, transpose identities relate each trace to its reversed word up to a sign, so only the even-length single-trace graviton generators survive \cite{Gadde:2025yoa,Chang:2026bil}.
Following \cite{Chang:2024zqi}, we call a non-zero finite-rank class \emph{monotone} if it admits a multi-graviton representative. 
Such a representative is $Q_0$-closed uniformly across ranks. 
A class without such a representative is \emph{fortuitous}, and its closure relies on trace relations at the chosen rank.

A separate distinction is obtained by restricting all letters to a common Cartan subalgebra.
We denote this operation by $\rho_C$ and the resulting algebra of Cartan polynomials by $\mathcal A_C$.
Since the transformations generated by $Q_0$ are Lie brackets, 
\begin{equation}
	\rho_CQ_0=0\,.
	\label{eq:classical-cartan-chain-map}
\end{equation}
It follows that Cartan restriction only depends on the classical cohomology class.
We call a non-zero classical class $F_0$ \emph{Coulomb} if $\rho_C(F_0)\ne0$ and \emph{non-Coulomb} if $\rho_C(F_0)=0$.

The strict notions of monotonicity and fortuity do not coincide with Coulombness and non-Coulombness, in spite of initial suggestions to this end \cite{Choi:2023znd,Choi:2023vdm,Chang:2025mqp}.
Indeed, there exist monotone classes which are non-Coulomb \cite{Chang:2025mqp,Choi:2025bhi,Kim:2026bhc,Kibe:2026qid}, and fortuitous classes do not necessarily vanish on the Cartan, even when considered modulo the addition of monotone classes \cite{Kibe:2026qid,Li:2026eub}.
In previous work, we suggested \cite{Kibe:2026qid} that a suitably generalized notion of monotonicity could incorporate such Coulomb-visible fortuitous classes into the set of monotones, such that \emph{strongly fortuitous} classes may only correspond to non-Coulomb classes, in analogy with earlier work in the context of the conifold theory \cite{Choi:2026faq} (see also \cite{Miao:2026zyl}).

The motivation behind this suggestion follows from a relation between certain dressings of Coulomb-visible fortuitous classes and monotone classes, which we briefly summarize here.
Choose a scalar $\Phi=\phi^1$ with eigenvalues $\xi_a$, and let 
\begin{equation}
	\Delta=\prod_{a<b}(\xi_a-\xi_b)^2
	\label{eq:scalar-discriminant}
\end{equation}
be the discriminant of its characteristic polynomial.
Although written in terms of eigenvalues, $\Delta$ is a gauge-invariant polynomial in scalar traces.
It is proven in \cite{Kibe:2026qid} that, for every $Q_0$-closed operator $F_0$,
\begin{equation}
	\Delta^kF_0=G_0+Q_0H_0\,, \qquad Q_0F_0=0\,,
	\label{eq:classical-discriminant-dressing}
\end{equation}
for some $k\geq0$, a multi-graviton expression $G_0$ and a multi-trace operator $H_0$.
To derive this relation, we temporarily allow inverse eigenvalue differences. 
This allows us to remove off-diagonal matrix fields, since they form $Q_0$ pairs when division by such differences is allowed.
The remaining diagonal variables can then be constructed from gravitons.
Clearing the denominators gives \eqref{eq:classical-discriminant-dressing}.
The resulting polynomial identity holds at the original rank and is non-trivial when $F_0$ is a fortuitous class.
Moreover, if $F_0$ is a non-Coulomb class, then
\begin{equation}
	\Delta^k F_0 = Q_0 H_0
\end{equation}
for some $k\geq0$ and a multi-trace operator $H_0$ \cite{Kibe:2026qid}.

\subsection{Perturbative lifting pairs}\label{ssec:quantum-lifting-pairs}

So far we have reviewed aspects of the cohomology of the classical supercharge $Q_0$.
In this subsection we ask which of its classes survive perturbative quantum corrections, postponing non-perturbative effects to Section~\ref{ssec:nonperturbative-lifting-problem}.
At each order in the loop expansion, we explain when a $Q_0$-closed representative can be corrected so that it remains closed.
For the class to be protected at that order, one should also check that it does not become exact.

Let $\mathcal Q$ denote the physical supercharge, which generates an exact symmetry of the quantum theory. 
After choosing representatives for the renormalized operators, we denote its action on the BPS letter complex by $Q$ and write \cite{Budzik:2023xbr,Budzik:2025zvu}
\begin{equation}
    Q=Q_0+\varepsilon Q_1+\varepsilon^2Q_2+\cdots\,.
    \label{eq:quantum-supercharge-expansion}
\end{equation}
Here $\varepsilon$ counts loops in the action of the supercharge, and $Q_0$ is the classical differential introduced above.
In the holomorphic twist, the $n$-loop correction $Q_n$ acts simultaneously on $n+1$ letters \cite{Budzik:2025zvu,Li:2026eub}.\footnote{In using explicit results from the holomorphic twist, we follow \cite{Li:2026eub} in assuming that twisting commutes with perturbative quantization of the composite operators under consideration.
See Section~3.5 and Appendix~B of that work for a discussion of this assumption.} 
For example, when $Q_1$ acts on a double-trace operator $AB$, it can act on one letter from each trace.
Since $\mathcal Q^2=0$, its action on the BPS letter complex satisfies $Q^2=0$. Expanding this identity through second order in $\varepsilon$ gives
\begin{equation}
    Q_0^2=0,\qquad \{Q_0,Q_1\}=0,\qquad Q_1^2=-\{Q_0,Q_2\}\,.
    \label{eq:quantum-nilpotence-relations}
\end{equation}
The second identity ensures that $Q_1$ preserves both $Q_0$-closed and $Q_0$-exact operators, so it induces an action on the classical cohomology $\mathcal H_0$.
For any $Q_0$-closed representative $F_0$, the third identity gives $Q_1^2F_0=-Q_0(Q_2F_0)$, so this induced action squares to zero.
It therefore defines the one-loop differential $d_1$ on $\mathcal H_0$, whose cohomology $\mathcal H_1$ consists of the classes that survive through first order in $\varepsilon$ \cite{Li:2026eub},
\begin{equation}
    d_1[F_0]_0=[Q_1F_0]_0\,,\qquad
    \mathcal H_1=\frac{\ker d_1}{\operatorname{im}d_1}\,.
    \label{eq:first-lifting-differential}
\end{equation}
More generally, we will write $\mathcal H_n$ for the cohomology that survives through order $\varepsilon^n$ in the expansion of the supercharge and $[\cdot]_n$ for a class in $\mathcal H_n$.

A non-zero relation
\begin{equation}
	d_1[F_0]_0=[T_1]_0
\end{equation}
is a lifting pairing at one loop, and we call $[F_0]_0$ its \emph{source} and $[T_1]_0$ its \emph{target}.
The source fails to remain closed, and the target is a non-zero class in $\mathcal H_0$ that lies in the image of $d_1$.
Both therefore disappear from $\mathcal H_1$ and belong to the same long multiplet after lifting.

At higher orders, $\mathcal{Q}$-closedness of a classical cohomology class typically requires corrections to the operator itself.
We call such a corrected operator, if it exists, a \emph{closed completion or continuation} of $F_0$, given by the formal expression
\begin{equation}
	\widehat F=F_0+\varepsilon F_1+\varepsilon^2F_2+\cdots, \qquad Q\widehat F=0\,.
	\label{eq:closed-completion}
\end{equation}
Expanding \eqref{eq:closed-completion} through second order gives
\begin{equation}
	Q_0F_1=-Q_1F_0\,,\qquad Q_0F_2=-T_2\,\quad \text{with}\quad  T_2=Q_2F_0+Q_1F_1\,.
	\label{eq:first-two-obstructions}
\end{equation}
We first solve for $F_1$, which is possible precisely when $d_1[F_0]_0=0$.
For a given choice of $F_1$, the equation for $F_2$ has a solution if and only if $T_2$ is $Q_0$-exact.
The question is therefore whether we can choose $F_1$ so that $[T_2]_0$ vanishes.

The obstruction to such a choice turns out to be the class $[T_2]_1\in\mathcal H_1$.
If this class vanishes, there exists a choice of $F_1$ which allows us to solve for $F_2$.
To see this, first note that $Q^2=0$ implies that $[T_2]_0$ lies in $\ker d_1$.
Now, since there is freedom in the choice of $F_1$, through the addition of any $Q_0$-closed operator $A_0$, we can shift $[T_2]_0$ by $d_1[A_0]_0$.
It follows that we can make $T_2$ $Q_0$-exact when $[T_2]_0$ lies in $\operatorname{im}d_1$, but this is precisely the condition that its class vanishes in $\mathcal H_1$.

This construction can be understood in terms of \emph{homotopy transfer}: at each order, the quantum corrections induce a differential on the classes that have survived the preceding orders, as explained in \cite{Budzik:2023xbr}.
We can determine this differential at any order by the same reasoning we used for $F_2$ as follows.
Suppose we have chosen $F_1,\ldots,F_{r-1}$ so that the operator $F^{<r}=\sum_{j=0}^{r-1}\varepsilon^jF_j$ is closed through order $\varepsilon^{r-1}$.
The first term that can remain in its variation is
\begin{equation}
	QF^{<r}=\varepsilon^rT_r+O(\varepsilon^{r+1})\,, \qquad T_r=\sum_{k=1}^r Q_kF_{r-k}\,.
	\label{eq:higher-lifting-obstruction}
\end{equation}
Applying $Q$ once more and using $Q^2=0$ gives $Q_0T_r=0$.
Adding $\varepsilon^rF_r$ to the operator changes the coefficient at order $\varepsilon^r$ from $T_r$ to $T_r+Q_0F_r$.
Thus, for the chosen lower-order corrections, we can solve for $F_r$ precisely when $T_r$ is $Q_0$-exact.
As in the calculation of $F_2$, there is freedom to shift the choices of the lower corrections provided that the equations already solved continue to hold.
At second order, changing $F_1$ shifted $[T_2]_0$ by an image of $d_1$.
At third order, changing $F_2$ gives the same $d_1$ freedom for $T_3$, while changing $F_1$ together with a compatible change of $F_2$ can also shift $[T_3]_1$ by an image of $d_2$.
In general, these ambiguities are removed in passing to the cohomology $\mathcal H_{r-1}$.
Thus, once we allow the lower-order corrections to vary, we can solve for $F_r$ precisely when $[T_r]_{r-1}=0$.

The order-$r$ differential $d_r$ assigns to each class in $\mathcal H_{r-1}$ its obstruction to remaining closed through order $\varepsilon^r$.
It defines the next cohomology,\footnote{To see that $d_r^2=0$, observe that the formal series $\varepsilon^{-r}QF^{<r}$ has constant term $T_r$ by \eqref{eq:higher-lifting-obstruction} and is $Q$-closed.
It therefore gives a closed completion of $T_r$, so $d_r[T_r]_{r-1}=0$.}
\begin{equation}
    d_r[F_0]_{r-1}=[T_r]_{r-1}\,, \qquad d_r^2=0\,, \qquad \mathcal H_r=\frac{\ker d_r}{\operatorname{im}d_r}\,.
    \label{eq:successive-lifting-cohomologies}
\end{equation}
The kernel of $d_r$ consists of the classes that can be kept closed through this order, and the quotient removes those that lift as targets.
We call a classical class $[F_0]_0$ \emph{perturbatively protected} if it survives as a non-zero class in $\mathcal H_r$ for every $r\geq1$.

\subsection{The quantum product}\label{ssec:quantum-corrected-product}

In the previous subsection, we explained when a classically closed operator can be corrected to remain closed at higher perturbative orders.
Classically, the ordinary product of two $Q_0$-closed operators is again closed because $Q_0$ obeys the graded Leibniz rule.
At one loop, $Q_1$ acts on pairs of letters \cite{Budzik:2025zvu,Kibe:2026qid} and can select one letter from each of two single traces $F$ and $G$, giving
\begin{equation}
    Q_1(FG)=(Q_1F)G+(-1)^{|F|}F(Q_1G)+B_1(F,G)\,,
    \label{eq:ordinary-product-defect}
\end{equation}
where $|F|$ is the fermion parity of $F$ and $B_1$ collects these cross-contractions.
Thus even when both factors are closed through one loop, their product can require a correction to remain closed at that order.

In this subsection, we use the Ward identity for the exact supercharge $\mathcal Q$ to define a quantum product at finite coupling for which $\mathcal Q$ obeys the graded Leibniz rule. We then relate this product to the perturbative construction of \cite{Budzik:2023xbr,Gaiotto:2024gii,Li:2026eub}. In particular, for two $Q_0$-closed factors, the one-loop correction to the product contributes a term that cancels the joining contribution $B_1$ in \eqref{eq:ordinary-product-defect}. More generally, the graded Leibniz rule ensures that if both factors are closed through a given loop order, their quantum product is closed through that order as well.

At fixed coupling, consider two local operators $A$ and $B$ annihilated by the exact supercharge $\mathcal Q$.
At distinct points, the supersymmetry Ward identity gives the variation of their product as the graded sum of the variations of the two insertions \cite{Baggio:2012rr}.
In radial quantization, this follows from integrating the conserved supercurrent over a three-sphere enclosing both insertions and deforming it into two small spheres around each insertion.
Since $\mathcal Q$ is a Poincar\'e supercharge, it commutes with translations, so $\mathcal QA(z,\bar z)=(\mathcal QA)(z,\bar z)$.
The separated product is therefore closed,
\begin{equation}
	\mathcal Q\bigl(A(z,\bar z)B(0)\bigr)=(\mathcal QA)(z,\bar z)B(0)+(-1)^{|A|}A(z,\bar z)(\mathcal QB)(0)=0\,.
	\label{eq:separated-product-closedness}
\end{equation}

To bring the two insertions together, we first examine how their product depends on their separation.
Following \cite{Budzik:2023xbr}, we use complex coordinates $z=(z^1,z^2)\equiv (z^{\dot{1}},z^{\dot{2}})$ on Euclidean spacetime adapted to the choice of supercharge $\mathcal Q$.
In our conventions, the relevant supersymmetry relations are
\begin{equation}
	\{\mathcal Q,\bar Q_{4\dot\alpha}\}=P_{-\dot\alpha}\,, \qquad P_{+\dot\alpha}=-i\partial_{z^{\dot\alpha}}\,, \qquad P_{-\dot\alpha}=-i\partial_{\bar z^{\dot\alpha}}\,.
	\label{eq:holomorphic-translation-algebra}
\end{equation}
For a $\mathcal{Q}$-closed operator $A$, an antiholomorphic derivative is therefore exact,
\begin{equation}
	\partial_{\bar z^{\dot\alpha}}A =\mathcal Q\bigl(i\bar Q_{4\dot\alpha}A\bigr)\,.
	\label{eq:antiholomorphic-derivative-exact}
\end{equation}
The corresponding holomorphic derivatives are the ones organized by the generating fields in \eqref{eq:generating-fields}.
Since $B$ is closed, the separated Ward identity gives the same exactness for the product,
\begin{equation}
	\partial_{\bar z^{\dot\alpha}}\bigl(A(z,\bar z)B(0)\bigr) =\mathcal Q\Bigl[ \bigl(i\bar Q_{4\dot\alpha}A\bigr)(z,\bar z)B(0) \Bigr]\,.
	\label{eq:anti-hol-deriv-AB}
\end{equation}
It follows that the cohomology class of the separated product depends holomorphically on $z$ for $z\ne0$.
To determine what happens as $z\to0$, we expand the product in local operators at the origin using the operator product expansion (OPE).
Choosing a fixed basis of local cohomology classes $[C_a(0)]_{\mathcal Q}$ at the origin, including holomorphic descendants, we write
\begin{equation}
    [A(z,\bar z)B(0)]_{\mathcal Q}
    =\sum_a f_a(z,\bar z)[C_a(0)]_{\mathcal Q}\,.
    \label{eq:cohomological-ope}
\end{equation}
For $z\neq0$, the left-hand side is holomorphic in cohomology. Since the basis classes are independent of $z$ and linearly independent, it follows that $\bar\partial f_a=0$ for each $a$. We therefore write $f_a(z)$ on the punctured ball about the origin.
Since spacetime has two complex coordinates $z^{\dot{\alpha}}$, by Hartogs' extension theorem each $f_a(z)$ extends holomorphically to the center of the ball, in contrast with the case of one complex coordinate.
Each $f_a$ thus has a Taylor expansion at the collision, and collecting its coefficients gives the regular cohomological OPE \cite{Budzik:2023xbr} \footnote{See also a talk by Chi-Ming Chang, \href{https://indico.global/event/16359/contributions/145410/}{\emph{Fortuity and Quantum Corrections to $Q$-cohomology}}, LITP Workshop on Quantum Black Holes, University of Michigan, 6 March 2026.}
\begin{equation}
	[A(z)B(0)]_{\mathcal Q} =\sum_{m,n\geq0}(z^1)^m(z^2)^n[C_{mn}(0)]_{\mathcal Q}\,.
	\label{eq:regular-cohomological-ope}
\end{equation}
Here and below we suppress $\bar z$ in the notation for insertions.
The constant term, which remains in the coincident limit, then defines the \emph{quantum product},
\begin{equation}
	[A]_{\mathcal Q}\circ[B]_{\mathcal Q} =[C_{00}]_{\mathcal Q}\,.
	\label{eq:regular-product-definition}
\end{equation}
We note that the full OPE may still contain singular $\mathcal Q$-exact terms \cite{Budzik:2023xbr,Li:2026eub}.
Taking the constant term after passing to cohomology removes this ambiguity.
Exchanging the two separated operators and then taking the constant term shows that the quantum product is graded commutative.

To show that the quantum product is associative, consider three $\mathcal Q$-closed operators and write $F(z,w)=[A(z)B(w)C(0)]_{\mathcal Q}$. 
As in the two-operator case, the coefficients of $F(z,w)$ in a fixed cohomology basis are holomorphic away from $z=0$, $w=0$ and $z=w$. 
These loci have complex codimension two, so Hartogs' theorem extends each coefficient holomorphically across their union, including $z=w=0$. 
OPE associativity in the underlying CFT identifies the two distinct iterations of the OPEs as expansions of the same $F(z,w)$ in their respective convergence regions \cite{Pappadopulo:2012jk}.

In more detail, for the bracketing $(A B)C$, we first take the constant term in $u=z-w$ at fixed $w$, and then the constant term in $w$. 
For $A(B C)$, we first take the constant term in $w$ at fixed $z$, and then the constant term in $z$. 
Since $F$ extends holomorphically to $z=w=0$, both prescriptions give its value at the origin,
\begin{align}
    \bigl([A]_{\mathcal Q}\circ[B]_{\mathcal Q}\bigr)\circ[C]_{\mathcal Q}
    &=\lim_{w\to0}\lim_{u\to0}F(w+u,w)=F(0,0)\,,
    \label{eq:quantum-product-left-associativity}\\
    [A]_{\mathcal Q}\circ\bigl([B]_{\mathcal Q}\circ[C]_{\mathcal Q}\bigr)
    &=\lim_{z\to0}\lim_{w\to0}F(z,w)=F(0,0)\,.
    \label{eq:quantum-product-right-associativity}
\end{align}
Thus the quantum product is associative, although local representatives of the two bracketings may differ by a $\mathcal Q$-exact term.

In Section~\ref{ssec:coulomb-targets}, we will also need to multiply a closed operator by a partially corrected one and compute the supersymmetry variation of their product.
We therefore need a product defined before passing to cohomology. 
We obtain one by averaging $A(z)B(0)$ over a sphere centerd at the origin \cite{Budzik:2023xbr}. Since the insertions remain separated on the sphere, the supersymmetry Ward identity \eqref{eq:separated-product-closedness} applies to the integrand.
Let $S_r^3$ be the sphere of radius $r$ about the origin, set $\Omega=dz^1\wedge dz^2$, and use the normalized Bochner--Martinelli kernel
\begin{equation}
	K(z)=\frac{1}{4\pi^2} \frac{\bar z^1d\bar z^2-\bar z^2d\bar z^1} {(|z^1|^2+|z^2|^2)^2}\,, \qquad \int_{S_r^3}\Omega\wedge K=1\,.
	\label{eq:regular-product-kernel}
\end{equation}
The analogue of the Cauchy formula in two complex variables gives, for any $f$ holomorphic on a neighborhood of the closed ball,
\begin{equation}
	\int_{S_r^3}\Omega\wedge K(z)\,f(z)=f(0)\,.
	\label{eq:bochner-martinelli-average}
\end{equation}
For two arbitrary operators $A$ and $B$ we now define the \emph{sphere product}
\begin{equation}
	\mathcal P_r(A,B) =\int_{S_r^3}\Omega\wedge K(z)\,A(z)B(0)\,,
	\label{eq:nonperturbative-regular-product}
\end{equation}
with $A$ and $B$ radially ordered.
When both inputs are closed, applying \eqref{eq:bochner-martinelli-average} to each coefficient of the cohomological OPE picks out its constant term, giving
\begin{equation}
	[\mathcal P_r(A,B)]_{\mathcal Q}=[A]_{\mathcal Q}\circ[B]_{\mathcal Q}\,.
\end{equation}
The same constant term is obtained for any sphere smaller than the distance to the nearest other insertion, so $[\mathcal P_r(A,B)]_{\mathcal Q}$ is independent of $r$ in this range.

For arbitrary $A$ and $B$, $\mathcal Q$ acts as
\begin{equation}
	\mathcal Q\mathcal P_r(A,B)=\mathcal P_r(\mathcal QA,B)+(-1)^{|A|}\mathcal P_r(A,\mathcal QB)\,.
	\label{eq:exact-sphere-product-Leibniz}
\end{equation}
This graded Leibniz rule ensures that the sphere product descends to cohomology.
Indeed, the product of two closed operators is closed, and shifting $A$ by $\mathcal QX$ with $B$ closed changes the product by the exact term $\mathcal Q\mathcal P_r(X,B)$.
The same reasoning applies to the second factor.

In perturbation theory we also write $\circ$ for the product on operator representatives used before passing to cohomology.
Its leading term is the ordinary product, and its loop expansion is
\begin{equation}
	A\circ B=AB+\sum_{j\geq1}\varepsilon^j\mathfrak m_j(A,B)\,,
	\label{eq:quantum-corrected-product}
\end{equation}
and its loop corrections $\mathfrak m_j$ have been computed \cite{Li:2026eub} using Feynman diagrams with a marked edge that joins the two insertions.
For closed inputs, this product agrees with the sphere product in cohomology.
The perturbative form of the graded Leibniz rule \eqref{eq:exact-sphere-product-Leibniz} is
\begin{equation}
	Q(A\circ B)=(QA)\circ B+(-1)^{|A|}A\circ(QB)\,,
	\label{eq:quantum-product-Leibniz}
\end{equation}
which the perturbative product satisfies for arbitrary $A$ and $B$ \cite{Li:2026eub}.
For $Q_0$-closed inputs, its one-loop term gives $Q_0\mathfrak m_1(A,B)=-B_1(A,B)$, as anticipated below \eqref{eq:ordinary-product-defect}.

\subsection{Lifting beyond perturbation theory}\label{ssec:nonperturbative-lifting-problem}

In Section~\ref{ssec:quantum-lifting-pairs}, we defined perturbative protection of a classical class to be its survival at all orders in the loop expansion.
A lifting amplitude that vanishes faster than every power of the expansion parameter would escape all of these tests.
To test for such non-perturbative lifting, we now ask whether the corresponding state remains BPS at sufficiently small non-zero coupling.

At complexified gauge coupling $\tau=\frac{\theta}{2\pi}+\frac{4\pi i}{g^2}$, the BPS states correspond to non-zero classes in the exact cohomology of renormalized local operators,
\begin{equation}
    \mathcal H_\tau = \frac{\ker\mathcal Q_\tau}{\operatorname{im}\mathcal Q_\tau}\,.
    \label{eq:exact-cohomology}
\end{equation}
To compare the exact cohomology with the classical one, choose a path $\tau(s)$ approaching weak coupling as $s\to0$ and write $\mathcal Q_s=\mathcal Q_{\tau(s)}$.
Then consider a lifting pair with source $F_s$ and target $T_s$, related at non-zero coupling by
\begin{equation}
    \mathcal Q_sF_s=\eta(s)T_s\,, \qquad \eta(s)\ne0 \quad\text{for }0<s<s_0\,.
    \label{eq:nonperturbative-lifting-family}
\end{equation}
We assume that, in the field conventions of Section~\ref{ssec:classical-complex}, the representatives chosen below have limits $F_s\to F_0$ and $T_s\to T_0$ that represent non-zero $Q_0$-cohomology classes.
Thus both states contribute to the classical cohomology, while for $0<s<s_0$ the source ceases to be closed and the target becomes exact.
An example of such a non-perturbative lifting amplitude is $\eta(s)=e^{-1/s}$, with $s$ taken as the weak-coupling expansion parameter.

The source in \eqref{eq:nonperturbative-lifting-family} is defined up to addition of a closed state.
For comparison with a classical class, it is useful to choose the source orthogonal to the closed states.
In radial quantization, work in an eigenspace of $\{\mathcal Q_s,\mathcal Q_s^\dagger\}$ above the BPS bound and subtract the projection of $F_s$ onto the closed states.
The resulting source obeys $\mathcal Q_s^\dagger F_s=0$.
With source and target equally normalized and their relative phase fixed by \eqref{eq:nonperturbative-lifting-family}, the pair obeys
\begin{equation}
    \mathcal Q_s^\dagger T_s=\overline{\eta(s)}F_s\,, \qquad \mathcal Q_sT_s=\mathcal Q_s^\dagger F_s=0\,.
    \label{eq:normalized-recombination-pair}
\end{equation}
In particular, $F_s$ lies in the image of $\mathcal Q_s^\dagger$ and is therefore orthogonal to every $\mathcal Q_s$-closed state.
We assume that the operators can be normalized so that both their representatives and their radial inner products approach their classical values as $s\to0$.
In particular, if $C_s$ is $\mathcal Q_s$-closed and $C_s\to C_0$, then $\langle F_0,C_0\rangle_0=0$.
In Section~\ref{ssec:multi-graviton-sources}, we use this orthogonality to constrain the classical limit of a lifting source.

We conclude this subsection by explaining under what assumption protection near weak coupling extends to arbitrary finite coupling.
We call a classical class \emph{non-perturbatively protected near weak coupling} if it admits a continuation $\mathcal O_\tau$ such that, along every path $\tau(s)$ approaching weak coupling, $\mathcal O_{\tau(s)}$ represents a non-zero class in $\mathcal H_{\tau(s)}$ for all sufficiently small $s>0$.

Under an additional analyticity assumption, a class that is non-perturbatively protected near weak coupling remains protected at every finite coupling.
To see this, suppose that its BPS representative near weak coupling extends throughout $\operatorname{Im}\tau>0$ as a normalized eigenstate,
\begin{equation}
    \{\mathcal Q_\tau,\mathcal Q_\tau^\dagger\}\mathcal O_\tau
       =\gamma(\tau)\mathcal O_\tau,
    \qquad
    \langle\mathcal O_\tau,\mathcal O_\tau\rangle_\tau=1,
    \label{eq:analytic-bps-continuation}
\end{equation}
where $\gamma(\tau)$ is a single-valued real-analytic function of $\operatorname{Re}\tau$ and $\operatorname{Im}\tau$.\footnote{We assume real analyticity only in the interior of the upper half-plane, which allows non-perturbative dependence such as $e^{-8\pi^2/g^2}$.
For motivation, see the discussion of coupling dependence along the conformal manifold in \cite{Beem:2016wfs} and of the absence of positive-coupling singularities in the planar theory in \cite{Russo:2013sba}.}
Fix $\theta$ and consider the eigenvalue along the corresponding path,
\begin{equation}
    \gamma_\theta(g)
       =\gamma\!\left(\frac{\theta}{2\pi}+\frac{4\pi i}{g^2}\right).
\end{equation}
Protection near weak coupling gives $\gamma_\theta(g)=0$ for all sufficiently small $g>0$.
Since $\gamma_\theta$ is real analytic on the connected interval $0<g<\infty$, it vanishes throughout that interval.
As $\theta$ was arbitrary, $\gamma(\tau)$ vanishes throughout the upper half-plane, so $\mathcal O_\tau$ represents a non-zero BPS class at every finite coupling.\footnote{Under the same assumption, a state that lifts near weak coupling can shorten at special finite couplings, but its eigenvalue cannot vanish on any open region of the upper half-plane.
For example, at fixed $\theta$, the real-analytic function $\gamma_\theta(g)=g^4(g^2-g_*^2)^2$ is positive for sufficiently small $g>0$ and vanishes at $g=g_*>0$.}

%%%%%%%%%%%%%%%%%%%%%%%%%%%%%%%%%%%%%%%%%%%%%%%%%%%%%%%%%%%%%%%%%%%%

\section{General restrictions on lifting}\label{sec:general-lifting-results}

In this section, we determine which classical multi-trace classes can occur as sources and targets of lifting.
In Section~\ref{ssec:multi-graviton-sources}, we construct a closed continuation for every monotone class and use the orthogonality of a lifting source to closed states to show that its classical limit must be fortuitous.
In Section~\ref{ssec:coulomb-targets}, we use the classical discriminant identity \eqref{eq:classical-discriminant-dressing} to show that every perturbative lifting target has vanishing Cartan restriction.
Together these statements imply that every Coulomb monotone is perturbatively protected, in agreement with the one-loop and all-order results of \cite{Kibe:2026qid,Li:2026eub}.

We also find an analogous statement for lifting targets beyond perturbation theory.
To this end, we first prove a discriminant identity at fixed coupling in Section~\ref{ssec:finite-dressing}.
For any closed operator $F_\tau$, it gives a multi-graviton representative of the quantum product $\Delta_\tau^{\circ k}\circ F_\tau$, where $\Delta_\tau$ is the quantum discriminant and $k\geq0$ is chosen sufficiently large.
In Section~\ref{ssec:finite-coupling-gravitons}, we use this identity to define Cartan restriction on $\mathcal Q_\tau$-cohomology and prove that it vanishes on lifting targets.
Under the continuity assumptions stated at the end of that section, the classical limit of such a target also has vanishing ordinary Cartan restriction.

\subsection{Lifting sources have fortuitous classical limits}\label{ssec:multi-graviton-sources}

We consider a lifting pair of the form \eqref{eq:nonperturbative-lifting-family} along a path $\tau(s)$ approaching weak coupling and show that its source has a fortuitous classical limit.
Under the analyticity assumption of Section~\ref{ssec:nonperturbative-lifting-problem}, such a pair remains lifted at generic finite coupling along its continuation.
The argument that we use relies on the existence of a closed continuation for every monotone class. 
We construct this continuation from the single gravitons $\mathcal G_0$ in \eqref{eq:single-graviton-representatives}, each of which is obtained classically by acting on a half-BPS scalar primary with generators of $\mathfrak{psu}(1,2|3)$. 
These generators (anti-)commute with $Q_0$, and the non-zero states they generate in this multiplet are $Q_0$-closed and non-exact. 
At finite coupling, $\mathfrak{psu}(1,2|3)$ remains an exact symmetry whose generators (anti-)commute with $\mathcal Q_\tau$, and the half-BPS multiplet is absolutely protected \cite{Dolan:2002zh,Kinney:2005ej}. 
Acting on the protected primary with the quantum generators thus gives the full multiplet of $\mathcal Q_\tau$-closed single gravitons $\mathcal G_\tau$, which reduce to their classical representatives $\mathcal G_0$ in the weak-coupling limit.\footnote{The single-graviton representative $\mathcal G_\tau$ could in principle depend on the coupling. In perturbation theory, the classical representatives used in Section 9.1 of \cite{Li:2026eub} remain closed to all orders without correction.}

For a classical multi-graviton $M_0=\mathcal G_{1,0}\cdots\mathcal G_{p,0}$, we take the quantum product of the corresponding finite-coupling single gravitons,
\begin{equation}
    [M_\tau]_{\mathcal Q_\tau}=[\mathcal G_{1,\tau}]_{\mathcal Q_\tau}\circ\cdots\circ[\mathcal G_{p,\tau}]_{\mathcal Q_\tau}\,,
    \qquad \mathcal Q_\tau M_\tau=0\,.
    \label{eq:exact-multi-graviton-completion}
\end{equation}
Here $\circ$ denotes the quantum product on $\mathcal Q_\tau$-cohomology defined in \eqref{eq:regular-product-definition}.
To compare with the classical operator $M_0$, we also need a closed representative of this product that approaches $M_0$ at weak coupling.
The sphere product of Section~\ref{ssec:quantum-corrected-product} gives a closed product of the individual representatives by \eqref{eq:exact-sphere-product-Leibniz}.
We assume that it admits a local representative approaching the ordinary product $M_0$ in the classical limit.
Taking linear combinations then gives a closed continuation of every classical monotone.

Now suppose, for contradiction, that the classical limit $F_0$ of a lifting source $F_s$ represents a non-zero monotone class, so that $F_0=M_0+Q_0H_0$ for some multi-graviton representative $M_0$. 
We assume that $H_0$ admits a renormalized continuation $H_s$ with $\mathcal Q_sH_s\to Q_0H_0$. 
Then $M_{\tau(s)}+\mathcal Q_sH_s$ is a closed family with limit $F_0$.
The lifting source $F_s$ is orthogonal to this family for $s>0$, so continuity of the radial inner product would give $\langle F_0,F_0\rangle_0=0$, contrary to the positive norm of $F_0$.
Thus, under the stated assumptions on the weak-coupling limits and the radial inner product, the classical limit $F_0$ of the lifting source $F_s$ in \eqref{eq:nonperturbative-lifting-family} represents a fortuitous class.

Note that the closed continuation \eqref{eq:exact-multi-graviton-completion}  also rules out a multi-graviton as the source of any perturbative $d_r$ lifting pair, in agreement with \cite{Li:2026eub}.

\subsection{Non-Coulomb targets in perturbation theory}\label{ssec:coulomb-targets}

Having excluded multi-gravitons as lifting sources, we now turn to lifting targets, first in perturbation theory.
Our aim is to show that every perturbative lifting target in the multi-trace sector has vanishing Cartan restriction.
We follow the discriminant-dressing argument introduced at one loop in \cite{Kibe:2026qid} and extended to all perturbative orders in \cite{Li:2026eub}.
Working at the level of operator representatives, we use the closed multi-graviton completions constructed above to show that, for each obstruction $T_r$, the dressed operator $\Delta^K T_r$ is $Q_0$-exact for some $K\geq0$.
Restricting this identity to the Cartan then gives $\rho_C(T_r)=0$.
This argument does not require the explicit form of the loop corrections $Q_n$.
In the following subsections, we develop the corresponding dressing argument at finite coupling.

Let $F=\sum_{j\geq0}\varepsilon^j F_j$ be a formal series of multi-trace operators at the chosen rank, and suppose that
\begin{equation}
    QF=\varepsilon^r T+O(\varepsilon^{r+1})\,,
    \qquad r\geq0\,.
    \label{eq:leading-formal-variation}
\end{equation}
For a partial closed completion $F=F^{<r}=\sum_{j=0}^{r-1}\varepsilon^j F_j$ with $r\geq1$, this coefficient is precisely the obstruction $T_r$ representing $d_r[F_0]_{r-1}$ in Section~\ref{ssec:quantum-lifting-pairs}. 
We will show by induction on $r$ that for any $F$ satisfying \eqref{eq:leading-formal-variation}, there exist an integer $K\geq0$ and a multi-trace $H$ such that
\begin{equation}
    \Delta^K T=Q_0H\,.
    \label{eq:dressed-target-exact}
\end{equation}
For $r=0$, we have $T=Q_0F_0$, so the claim holds with $K=0$.
For $r\geq1$, the order-zero closure equation gives $Q_0F_0=0$. We can therefore apply the classical discriminant identity \eqref{eq:classical-discriminant-dressing} to $F_0$. 
It gives
\begin{equation}
    \Delta^k F_0=G_0+Q_0H_0
    \label{eq:source-discriminant-relation}
\end{equation}
for some $k\geq0$, a multi-graviton expression $G_0$, and some multi-trace $H_0$.

The point of dressing $F_0$ is that both terms on the right-hand side of \eqref{eq:source-discriminant-relation} admit closed continuations to all orders in perturbation theory.
Section~\ref{ssec:multi-graviton-sources} gives a closed completion $\widehat G$ of the multi-graviton $G_0$, while the exact term $Q_0H_0$ continues to $QH_0$. 
Similarly, $\Delta^k$ is a polynomial in half-BPS scalar traces, so it also admits a closed continuation
\begin{equation}
    \widehat D_k=\Delta^k+O(\varepsilon)\,,
    \qquad Q\widehat D_k=0\,.
    \label{eq:completed-discriminant}
\end{equation}
It follows that the difference between the dressed series $\widehat D_k\circ F$ and the closed operator $\widehat G+QH_0$ starts at $O(\varepsilon)$. 
We may therefore divide the difference by $\varepsilon$ to obtain a new formal series,
\begin{equation}
    B=\frac{\widehat D_k\circ F-\widehat G-QH_0}{\varepsilon}\,.
    \label{eq:order-reduction-operator}
\end{equation}
Here $\circ$ is the perturbative product \eqref{eq:quantum-corrected-product}, which is defined on operator representatives and therefore applies to the partially closed series $F$. 
Since $\widehat D_k$ is bosonic and closed, the graded Leibniz rule \eqref{eq:quantum-product-Leibniz} gives
\begin{equation}
    QB=\frac{\widehat D_k\circ QF}{\varepsilon}
      =\varepsilon^{r-1}\Delta^k T+O(\varepsilon^r)\,,
    \label{eq:reduced-leading-variation}
\end{equation}
where the second equality uses \eqref{eq:leading-formal-variation}, together with $\widehat D_k=\Delta^k+O(\varepsilon)$ and the fact that the quantum product reduces to the ordinary product at leading order.
It follows that $QB$ has the form \eqref{eq:leading-formal-variation} at order $r-1$, with coefficient $\Delta^kT$.
The induction hypothesis therefore gives $\Delta^{k'}(\Delta^kT)=Q_0H$ for some $k'\geq0$, proving \eqref{eq:dressed-target-exact} with $K=k+k'$.

Since $\rho_C Q_0=0$ and $\rho_C(\Delta)$ is a non-zero polynomial, \eqref{eq:dressed-target-exact} immediately gives
\begin{equation}
    \rho_C(T_r)=0\,,\qquad r\geq1\,,
    \label{eq:perturbative-target-cartan-vanishing}
\end{equation}
for every choice of lower-order corrections satisfying the closure equations.
At one loop this reduces to $\rho_C(Q_1F_0)=0$, as in \cite{Kibe:2026qid}. 
At higher orders, the representative $T_r$ depends on these choices, but our induction shows directly that some power of $\Delta$ makes each such representative $Q_0$-exact. The same Cartan-vanishing result was obtained in Proposition 9.6 of \cite{Li:2026eub} by applying the Leibniz rule for $d_r$ to the discriminant-dressed source in $\mathcal H_{r-1}$.

Finally, $\rho_C$ is well defined on $\mathcal H_0$ because it annihilates $Q_0$-exact operators. 
Suppose it is well defined on $\mathcal H_{r-1}$. Since $T_r$ represents $d_r[F_0]_{r-1}$, \eqref{eq:perturbative-target-cartan-vanishing} shows that $\rho_C$ annihilates every $d_r$-image. 
It therefore descends to $\mathcal H_r=\ker d_r/\operatorname{im}d_r$. 
By induction,
\begin{equation}
    \rho_C d_r=0\,,\qquad r\geq1\,.
    \label{eq:cartan-page-restriction}
\end{equation}
Together with the preceding subsection, this shows that every non-zero perturbative lifting pair in the multi-trace sector has a fortuitous source and a non-Coulomb target. 
In particular, a Coulomb multi-graviton survives as a non-zero class at every perturbative order. 
A non-Coulomb multi-graviton can still lift as a target.

\subsection{Discriminant identity at finite coupling}\label{ssec:finite-dressing}

In Section~\ref{ssec:coulomb-targets}, we used the classical discriminant identity \eqref{eq:classical-discriminant-dressing} to constrain perturbative lifting targets.
The identity states that every $Q_0$-closed multi-trace operator becomes cohomologous to a multi-graviton after multiplication by a sufficiently high power of the scalar discriminant.
To constrain lifting targets beyond perturbation theory, we now prove the corresponding statement at fixed finite coupling $\tau$.
Let $\Delta_\tau$ be the protected continuation of the scalar discriminant.
We will show that for every $\mathcal Q_\tau$-closed multi-trace operator $F_\tau$, there is an integer $k\geq0$ such that
\begin{equation}
    \Delta_\tau^{\circ k}\circ F_\tau
       =G_\tau+\mathcal Q_\tau H_\tau\,,
    \label{eq:finite-dressing-result}
\end{equation}
where $\Delta_\tau^{\circ k}$ is the $k$-th quantum power of $\Delta_\tau$ and $G_\tau$ is a multi-graviton formed with the quantum product as in \eqref{eq:exact-multi-graviton-completion}.

To this end, we first recall how the discriminant identity was established in the classical $Q_0$ complex in Section~6.2 of \cite{Kibe:2026qid}.
We work in a gauge in which the scalar $\phi^1$ is diagonal and allow division by differences of its eigenvalues.
An invertible field redefinition then arranges all off-diagonal letters into $Q_0$-pairs.
A second change of variables replaces each remaining Cartan letter by a $Q_0$-closed variable.
We solve for these variables in terms of gravitons of different trace lengths, using only differences of eigenvalues of $\phi^1$ in the denominators.
In the new variables, $Q_0$ acts only on the off-diagonal pairs, which contribute trivially to cohomology.
Every class therefore has a representative expressed in terms of gravitons, and a sufficiently high power of the scalar discriminant clears its denominators.
This gives the classical version of \eqref{eq:finite-dressing-result}.

At finite coupling, we begin with the second step of the classical argument and use a set of protected scalar gravitons to define the quantum scalar Cartan variables.
As we will explain in Section~\ref{sssec:qcv}, this construction requires division by differences of the quantum eigenvalues of $\phi^1$, which is possible once we adjoin the individual eigenvalues and allow inverse powers of $\Delta_\tau$.
Protection of the chiral-ring product then ensures that evaluating the classical Cartan formula of any scalar graviton on these variables gives its finite-coupling cohomology class.
Acting with supercharges and holomorphic derivatives gives the remaining Cartan letters and extends this matching to the graviton descendants.
We call the resulting set of letters the \emph{quantum Cartan variables}.

In the first classical step, eliminating the off-diagonal $Q_0$-pairs showed that the remaining variables suffice to describe every cohomology class.
In Section~\ref{sssec:rational-mg-reps}, we establish the corresponding conclusion at finite coupling by induction on the same non-negative integer grading $W=E-q_1$ used in the classical construction.
At $W=0$, the multi-trace cohomology is generated by scalar gravitons built from $\phi^1$.
It therefore suffices to express each class $F$ of positive grading as a sum of products of a multi-graviton factor of positive grading and a closed class of strictly smaller grading.

To obtain this reduction, we choose a Poincar\'e supercharge $q$ and a conformal supercharge $s$ whose anti-commutator acts as $W$ on cohomology.
For $W(F)>0$, we can therefore recover $F$ from $q(sF)+s(qF)$ by dividing by $W(F)$.
To find the multi-graviton factors in this expression, we use the two protected currents whose contour actions generate $s$.
Each current is a single graviton of grading three, but in quantum Cartan variables every term is a product of a letter of grading one and a letter of grading two.
Allowing inverse powers of $\Delta_\tau$ lets us reconstruct the two Cartan letters separately from protected gravitons, with coefficients rational in the quantum eigenvalues of $\Phi$.
We average the resulting rational scalar coefficient in each term over the Weyl group to ensure gauge invariance and absorb it into either factor, since it has grading zero.
We emphasize that the scalar denominators are what allow us to factorize each grading-three current as a sum of products of multi-gravitons of gradings one and two.

We proceed to show that, in each term of the contour action on $F$, one of these factors can be taken outside the integral.
The remaining contour integral thus gives a closed class of strictly smaller grading than $F$.
Applying the contour argument to $qF$ gives the same decomposition for $s(qF)$, while the graded Leibniz rule gives it for $q(sF)$.
Since their sum is $W(F)F$, this gives the required reduction for $F$ itself.
Iterating this procedure down to $W=0$ expresses $F$ completely in terms of multi-gravitons with inverse powers of $\Delta_\tau$ allowed.
In Section~\ref{sssec:clearing-denoms}, we clear the denominators to obtain the dressing identity \eqref{eq:finite-dressing-result} in the original cohomology.

Throughout the proof we write $\mathcal Q=\mathcal Q_\tau$ and work in its cohomology, with quantum products understood unless stated otherwise.

\subsubsection{Quantum Cartan variables}\label{sssec:qcv}

Let $\xi_j^1$ denote the eigenvalues of $\Phi\equiv\phi^1$.
Classically, they are determined by the single traces
\begin{equation}
    \Tr[\Phi^k]=\sum_j(\xi_j^1)^k\,,
\end{equation}
with $k=2,\ldots,N$ for $SU(N)$ by tracelessness and $k=2,4,\ldots,2r$ for an orthogonal or symplectic group of rank $r$, whose non-zero eigenvalues occur in opposite pairs.
As in Section~6.2 of \cite{Kibe:2026qid}, we work where the eigenvalues of $\Phi$ are distinct and choose a gauge in which $\Phi$ is diagonal.
A mixed trace with a single insertion of $\phi^m$ then depends only on its diagonal entries $\xi_j^m=(\phi^m)_{jj}$,
\begin{equation}
    \Tr[\Phi^\ell\phi^m]=\sum_j(\xi_j^1)^\ell\xi_j^m\,,
    \qquad m=2,3.
    \label{eq:classical-scalar-mixed-traces}
\end{equation}
For $SU(N)$ we take $\ell=1,\ldots,N-1$ and use tracelessness, while for the orthogonal and symplectic groups we take $\ell=1,3,\ldots,2r-1$ and use the pairing of opposite eigenvalues.
In each case the resulting linear system determines the independent diagonal entries of $\phi^m$ in terms of the single traces, with differences of eigenvalues of $\Phi$ in the denominators.

At finite coupling, we denote a closed single-graviton representative by $(\Tr[\cdot])_\tau$ and normalize the protected scalar traces so that their values in Coulomb vacua agree with their classical Cartan polynomials.
The protected traces of powers of $\Phi$ determine the coefficients of its characteristic polynomial.
We temporarily adjoin its roots $\mathscr X_j^1$ as commuting variables, which we call the quantum eigenvalues of $\Phi$.
Their power sums reproduce the protected traces,
\begin{equation}
    \bigl(\Tr[\Phi^k]\bigr)_\tau=\sum_j(\mathscr X_j^1)^k\,.
    \label{eq:quantum-scalar-power-sums}
\end{equation}
We multiply polynomials in the individual $\mathscr X_j^1$ using the quantum product $\circ$ of Section~\ref{ssec:quantum-corrected-product} on their coefficients.
Whenever the result is symmetric in the roots, we can express it entirely in terms of the protected traces, with $\circ$ as their product.

To determine the Cartan components of the other two scalars, we allow inverse powers of the quantum discriminant
\begin{equation}
    \Delta_\tau=\prod_{i<j}(\mathscr X_i^1-\mathscr X_j^1)^2\,.
    \label{eq:quantum-scalar-discriminant}
\end{equation}
Since $\Delta_\tau$ is symmetric in the roots, it is a polynomial in the protected traces $(\Tr[\Phi^k])_\tau$ with multiplication given by $\circ$.
We define $\mathscr X_j^2$ and $\mathscr X_j^3$ through the protected mixed traces with a single scalar insertion,
\begin{equation}
    \bigl(\Tr[\Phi^\ell\phi^m]\bigr)_\tau
       =\sum_j(\mathscr X_j^1)^\ell\mathscr X_j^m\,,
    \qquad m=2,3.
    \label{eq:quantum-scalar-mixed-traces}
\end{equation}
For each $m$, this is the same linear system as in \eqref{eq:classical-scalar-mixed-traces}.
Each eigenvalue difference is a factor of $\Delta_\tau$, so allowing its inverse powers suffices to express the $\mathscr X_j^m$ in terms of the protected mixed traces with coefficients rational in the $\mathscr X_j^1$.

To see why the same Cartan components also reproduce scalar gravitons with several insertions of $\phi^2$ or $\phi^3$, set $L=t\phi^2+u\phi^3$.
Classically, the F-term relation $[\Phi,L]=0$ makes $L$ diagonal in the same basis as $\Phi$ wherever the eigenvalues of $\Phi$ are distinct \cite{Berenstein:2005aa,Kinney:2005ej}.
We can therefore write $\Tr[(\Phi+L)^k]=\sum_j(\xi_j^1+L_{jj})^k$ and substitute for each $L_{jj}$ its solution from the mixed traces $\Tr[\Phi^\ell L]$.
After summing over $j$, this expresses the single trace on the left in terms of products of $\Tr[\Phi^n]$ and $\Tr[\Phi^\ell L]$, with powers of the scalar discriminant allowed in the denominator.

At fixed $t,u$, the chiral-ring product of these trace operators agrees with our quantum product \eqref{eq:regular-product-definition}, since both take the constant term of their OPE.
Its coefficients are fixed by protected two- and three-point functions \cite{Heslop:2001gp}, so the same identity holds at finite coupling with quantum products between the protected traces.\footnote{For each non-zero polarization, $\Phi$ and $L$ can be chosen as the two complex scalars of an adjoint hypermultiplet for an $\mathcal N=2$ subalgebra containing $\mathcal Q$.
This identifies the product with the Higgs branch chiral-ring product \cite{Beem:2017ooy}, which is protected under exactly marginal deformations \cite{Beem:2013sza,Niarchos:2018mvl}.}
By linearity of the mixed-trace equations \eqref{eq:quantum-scalar-mixed-traces}, the quantum Cartan components of $L$ are $t\mathscr X_j^2+u\mathscr X_j^3$, giving
\begin{equation}
    \bigl(\Tr[(\Phi+L)^k]\bigr)_\tau
       =\sum_j\bigl(\mathscr X_j^1+t\mathscr X_j^2+u\mathscr X_j^3\bigr)^{\circ k}.
    \label{eq:exact-scalar-matching}
\end{equation}
Here $\circ k$ denotes the $k$-th quantum power, so that when the right-hand side is written in terms of protected traces, those traces are multiplied using $\circ$.
We call the single trace on the left the polarized scalar graviton, and comparing coefficients of $t$ and $u$ gives the Cartan formula for each scalar graviton.

We now extend this identification to gravitons containing fermions, the field strength and derivative letters.
Since these gravitons are descendants of the polarized scalar gravitons, we can use the supercharges that generate the protected graviton multiplets of Section~\ref{ssec:gravitons-and-cartan} to construct the remaining quantum Cartan variables.

The Poincar\'e supercharges $Q_+^m$ and $\bar Q_{m\dot\alpha}$ belong to $\mathfrak{psu}(1,2|3)$.
We denote their actions on $\mathcal Q$-cohomology by $\mathsf Q^m$ and $\overline{\mathsf Q}_{m\dot\alpha}$, respectively, with the normalization in \eqref{eq-app-poincare-algebra}.
Their Ward identities give the graded Leibniz rule for the quantum product by the same argument as in Section~\ref{ssec:quantum-corrected-product}.
Acting with these supercharges on the power sums \eqref{eq:quantum-scalar-power-sums} thus determines their action on the individual quantum eigenvalues $\mathscr X_j^1$.

To determine how the quantum scalar variables transform, we use the shortening conditions of the polarized scalar gravitons.
Let $v=(1,t,u)$.
It follows from the scalar transformations \eqref{eq-app-classical-scalar-transformations} that $v_m\phi^m$ is annihilated by $v_m Q_+^m$ and by $w^m\bar Q_{m\dot\alpha}$ whenever $w^m v_m=0$.
The half-BPS shortening conditions therefore imply that the polarized scalar graviton in \eqref{eq:exact-scalar-matching} is annihilated at finite coupling by
\begin{equation}
    \mathsf Q^1+t\mathsf Q^2+u\mathsf Q^3\,,
    \qquad
    \overline{\mathsf Q}_{2\dot\alpha}-t\overline{\mathsf Q}_{1\dot\alpha}\,,
    \qquad
    \overline{\mathsf Q}_{3\dot\alpha}-u\overline{\mathsf Q}_{1\dot\alpha}\,.
    \label{eq:shortening-q}
\end{equation}

We claim that the same shortening conditions hold for each individual quantum Cartan variable $\mathscr X_j=\mathscr X_j^1+t\mathscr X_j^2+u\mathscr X_j^3$.
Indeed, letting $\mathsf q$ denote any of the combinations in \eqref{eq:shortening-q}, acting with $\mathsf q$ on \eqref{eq:exact-scalar-matching} gives
\begin{equation}
    \sum_j \mathscr X_j^{k-1}\mathsf q\mathscr X_j=0
    \label{eq:quantum-cartan-shortening-system}
\end{equation}
for each trace power $k$.
At $t=u=0$, these equations for $\mathsf q\mathscr X_j$ have the same invertible coefficient matrix as the mixed-trace equations \eqref{eq:quantum-scalar-mixed-traces}, with $\ell=k-1$.
Thus $\mathsf q\mathscr X_j=0$ at $t=u=0$ for every $j$.
Expanding in $t,u$, the coefficients of $\mathsf q\mathscr X_j$ at each successive order obey the same homogeneous system once the lower-order coefficients vanish.
It follows that $\mathsf q\mathscr X_j=0$ for every polarization.

The first shortening condition,
\begin{equation}
    (\mathsf Q^1+t\mathsf Q^2+u\mathsf Q^3)\mathscr X_j=0\,,
    \label{eq:first-shortening}
\end{equation}
implies that $\mathsf Q^m\mathscr X_j^n$ is antisymmetric in $m,n$.
The other two imply that $\overline{\mathsf Q}_{m\dot\alpha}\mathscr X_j^n$ vanishes for $m\ne n$ and that its three diagonal components are equal.
We therefore define the fermionic Cartan variables by
\begin{equation}
    \mathsf Q^m\mathscr X_j^n=\epsilon^{mnp}\widehat\psi_{p,j},
    \qquad
    \overline{\mathsf Q}_{m\dot\alpha}\mathscr X_j^n=\delta_m^n\widehat\lambda_{\dot\alpha,j}.
    \label{eq:coordinate-shortening}
\end{equation}
We define the field-strength variable by $\widehat f_j=\mathsf Q^1\widehat\psi_{1,j}$.
The supersymmetry algebra then determines the remaining transformations of the quantum Cartan variables.
As shown in Appendix~\ref{app-cartan-supercharges}, these agree with those of the classical Cartan letters.

Acting with supercharges and holomorphic derivatives on both sides of \eqref{eq:exact-scalar-matching} therefore gives the classical Cartan formula for each graviton descendant evaluated on the quantum Cartan variables.
Conversely, to reconstruct the individual Cartan letters from gravitons, we follow Section~6.2 of \cite{Kibe:2026qid} and organize the letters by their grading $W=E-q_1$.
For an independent letter $Y$ of positive grading $v$, choose the single graviton $\mathcal G_{d,Y}$ of trace length $d$ whose classical expression contains $\Tr[\Phi^{d-1}Y]$ with unit coefficient.
Its quantum Cartan expression takes the form
\begin{equation}
    [(\mathcal G_{d,Y})_\tau]_{\mathcal Q}
       =\sum_j(\mathscr X_j^1)^{d-1}\mathscr Y_j
         +R_{d,Y}(\mathscr X^1,\mathscr Y_{<v}),
    \label{eq:finite-dressing-triangular-graviton}
\end{equation}
where $\mathscr Y_j$ is the quantum counterpart of the $j$-th Cartan component of $Y$.
The displayed sum comes from the single $Y$ insertion.
In each term of $R_{d,Y}$, at least two positive-grading letters share the grading $v$, so each has grading below $v$.
We can therefore solve for the letters in increasing order of grading.
Once the lower-grading letters are known, varying $d$ gives the same linear system for the $\mathscr Y_j$ as in the scalar mixed-trace equations \eqref{eq:quantum-scalar-mixed-traces}.
Allowing inverse powers of $\Delta_\tau$, we thus recover each $\mathscr Y_j$ from gravitons with coefficients rational in the $\mathscr X_j^1$.

\subsubsection{Rational multi-graviton representatives}\label{sssec:rational-mg-reps}

To prove that gravitons generate the multi-trace cohomology once inverse powers of $\Delta_\tau$ are allowed, we proceed by induction on the same non-negative integer grading $W$ used in the classical construction of \cite{Kibe:2026qid}.
Recall that on $\mathcal Q$-cohomology,
\begin{equation}
    W=E-q_1=2J_L^3+q_2+q_3,
    \label{eq:finite-dressing-weight}
\end{equation}
where the second equality follows because BPS representatives saturate \eqref{eq:bps-bound}.
In particular, the grading can be expressed entirely in terms of angular momentum and $R$-charges.
At $W=0$ we have $E=q_1$, so only the half-BPS scalar $\Phi$ contributes and its traces generate the multi-trace cohomology at this grading.
Since $W(\Delta_\tau)=0$, allowing inverse powers of $\Delta_\tau$ preserves the grading.
The quantum Cartan variables have the same gradings as their classical counterparts,
\begin{equation}
    W(\mathscr{X}^2)=W(\mathscr{X}^3)=W(\widehat\psi_2)=W(\widehat\psi_3)
        =W(\widehat\lambda_{\dot\alpha})=1,
    \qquad
    W(\widehat\psi_1)=W(\widehat f)=2,
    \label{eq:finite-dressing-coordinate-weights}
\end{equation}
and each holomorphic derivative raises $W$ by one.

For the induction step, let $F$ be a class of grading $W(F)>0$ and assume that every class of strictly smaller grading has a multi-graviton representative once we allow inverse powers of $\Delta_\tau$.
It then suffices to express $F$ as a sum of products $C\circ F'$, where $C$ is a multi-graviton factor of positive grading and $F'$ is a closed class of smaller grading.
To obtain such a decomposition, we use two supercharges whose anticommutator acts as $W$.
Writing $\overline{\mathsf S}^{m\dot\alpha}$ for the conformal partners of the Poincar\'e supercharges $\overline{\mathsf Q}_{m\dot\alpha}$, we set
\begin{equation}
    q=\overline{\mathsf Q}_{2\dot1}+\overline{\mathsf Q}_{3\dot2},
    \qquad
    s=\overline{\mathsf S}^{2\dot1}+\overline{\mathsf S}^{3\dot2}.
    \label{eq:finite-dressing-supercharge-pair}
\end{equation}
As shown in Appendix~\ref{app-grading-supercharges}, the dotted-spin contributions to their anti-commutator cancel and the $R$-symmetry contributions add up to $-q_1$.
On $\mathcal Q$-cohomology we thus have
\begin{equation}
    \{q,s\}=E-q_1=W.
    \label{eq:finite-dressing-supercharge-ward}
\end{equation}
Since $q^2=s^2=0$, both supercharges preserve $W$.
To identify the positive-grading multi-graviton factors in $W(F)F=q(sF)+s(qF)$, we examine the two protected currents whose contour actions generate $s$.

\subsubsection*{Factorization of the currents}

To describe how the two currents act on $F$, we first define the contour action associated to a $\mathcal Q$-closed operator $A$ and a holomorphic polynomial $p$.
Recall from \eqref{eq:antiholomorphic-derivative-exact} that anti-holomorphic translations are $\mathcal Q$-exact.
For a closed operator $A$, this gives an operator-valued $(0,1)$-form $A^{(1)}$, its first descendant, satisfying
\begin{equation}
    A^{(1)}=i\,d\bar z^{\dot\alpha}\bar Q_{4\dot\alpha}A,
    \qquad
    \mathcal Q A^{(1)}=-\bar\partial A.
    \label{eq:finite-dressing-descent}
\end{equation}
Following \cite{Budzik:2023xbr}, we define the action of $\mathscr D_{A,p}$ on a closed insertion $F(0)$ by integrating the first descendant of $A$ with weight $p(z)$ over a sphere surrounding the origin,
\begin{equation}
    \mathscr D_{A,p}(F)
       =\int_{S_r^3}\Omega\wedge p(z)A^{(1)}(z)F(0),
    \qquad
    \Omega=dz^1\wedge dz^2.
    \label{eq:descendant-contour-operation}
\end{equation}
The first descent relation \eqref{eq:finite-dressing-descent} and Stokes' theorem ensure that this action is well defined on the cohomology classes of $A$ and $F$.
To see why it is also independent of $r$ in cohomology, consider the region between two such spheres containing no other insertion.
By Stokes' theorem, the difference of the two contour integrals is the integral of $\Omega\wedge p(z)\bar\partial A^{(1)}(z)F(0)$ over this region.
This difference is $\mathcal Q$-exact because the second descendant, a $(0,2)$-form $A^{(2)}$, satisfies $\bar\partial A^{(1)}=-\mathcal Q A^{(2)}$, as shown in \eqref{eq-app-descent-equations}.

The two currents that generate $s$ belong to the stress-tensor multiplet \cite[Sec.~4.3]{Bomans:2025klo}.
As explained in Appendix~\ref{app-conformal-currents}, they are descendants of the protected quadratic scalars,
\begin{equation}
    U^{mm}_\tau=\bigl(\Tr(\phi^m\phi^m)\bigr)_\tau,
    \qquad
    \mathcal A_{2,\tau}=\tfrac12\mathsf Q^3\mathsf Q^1 U^{22}_\tau,
    \qquad
    \mathcal A_{3,\tau}=\tfrac12\mathsf Q^1\mathsf Q^2 U^{33}_\tau,
    \label{eq:finite-dressing-graviton-descendants}
\end{equation}
where $\mathsf Q^m$ are the Poincar\'e supercharges of Section~\ref{sssec:qcv}.
As shown in \eqref{eq-app-current-modes}, the contour action of $\mathcal A_{m,\tau}$ with constant weight generates $\mathsf Q^m$, while the linear weight $z^{\dot\alpha}$ generates $\overline{\mathsf S}^{m\dot\alpha}$.
For the two components entering $s$, this gives
\begin{equation}
    sF=\nu_\tau\left(
       \mathscr D_{\mathcal A_{2,\tau},\,z^{\dot1}}(F)
       +\mathscr D_{\mathcal A_{3,\tau},\,z^{\dot2}}(F)
    \right),
    \label{eq:finite-dressing-conformal-contour}
\end{equation}
where $\nu_\tau$ is the common normalization of the constant and linear contour actions.

The two currents are the finite-coupling counterparts of the single BMN gravitons $(w_2)^2$ and $(w_2)^3$, respectively \cite{Choi:2023znd,Choi:2023vdm}.
Since the Poincar\'e supercharges act on the quantum Cartan variables in the same way as on the classical Cartan letters, we obtain their quantum Cartan expressions by direct substitution.
Explicitly, as derived in \eqref{eq-app-current-descendants}, we have
\begin{equation}
\begin{aligned}
    \mathcal A_{2,\tau}
       &=\sum_j\left(\mathscr{X}_j^2\widehat f_j
                    +\widehat\psi_{3,j}\widehat\psi_{1,j}\right),\\
    \mathcal A_{3,\tau}
       &=\sum_j\left(\mathscr{X}_j^3\widehat f_j
                    +\widehat\psi_{1,j}\widehat\psi_{2,j}\right).
\end{aligned}
    \label{eq:finite-dressing-graviton-cartan}
\end{equation}
The crucial observation is that in each term the total grading $W=3$ is shared between a factor of grading one and a factor of grading two, as follows from \eqref{eq:finite-dressing-coordinate-weights}.

To factorize the current itself into multi-graviton factors, we use \eqref{eq:finite-dressing-triangular-graviton} to express its two Cartan letters in each term separately in terms of gravitons.
All dependence on the Cartan index $j$ is then carried by the rational scalar coefficients.
Since the current is Weyl invariant, we may average the product of these coefficients over the residual Weyl group.\footnote{In the trace-only $SO(2r)$ sector, we also average over a single Cartan sign flip, which preserves all traces and excludes the Pfaffian.}
With a common power of $\Delta_\tau$ as denominator, the averaged numerator of these coefficients is a polynomial in traces of $\Phi$.
The coefficient is thus a gauge-invariant multi-graviton expression of grading zero and can be absorbed into either factor.
This gives the graviton factorization
\begin{equation}
    \mathcal A_{m,\tau}=\sum_a A_{ma}\circ B_{ma},
    \qquad
    W(A_{ma}),W(B_{ma})>0,
    \qquad
    W(A_{ma})+W(B_{ma})=3,
    \label{eq:finite-dressing-graviton-factorization}
\end{equation}
where each term is a product of two multi-graviton factors of gradings one and two, with inverse powers of $\Delta_\tau$ allowed.

\subsubsection*{Lowering the grading}

Consider the contribution $\mathscr D_{\mathcal A_{m,\tau},p}(F)$ of either current to $sF$, with $p$ the corresponding linear weight in \eqref{eq:finite-dressing-conformal-contour}.
Our aim is to use the factorization \eqref{eq:finite-dressing-graviton-factorization} to separate one of the two multi-graviton factors from the contour integral.
To this end, we first exchange $F$ with $\mathcal A_{m,\tau}$, placing the current at the center and the first descendant of $F$ on the surrounding sphere.
With the current at the centre, we can use its factorization and the graded Leibniz rule to let the contour act on one multi-graviton factor at a time, leaving the other outside the integral.

Keep the insertion points fixed, with $F$ at $0$ and $\mathcal A_{m,\tau}$ at $z$.
The original contour weight is $p(z)$, but after the exchange the contour coordinate becomes $w=-z$, so that the weight reads $p(-w)$.
The contour now acts on the insertion at $z$, so its OPE with $F$ produces local operators $C(z)$ at that point.
To compare with the original contour action at $0$, we Taylor expand $C(z)$ about $0$ in cohomology.
Writing $J=(j_1,j_2)$ for the orders of differentiation in the two holomorphic directions, we have
\begin{equation}
\begin{aligned}
    C(z)&=\sum_{J\in\mathbb Z_{\geq0}^2}
       \frac{z^J}{J!}\,\partial^J C(0),\\
    z^J&=(z^1)^{j_1}(z^2)^{j_2},
    \qquad
    \partial^J=\partial_{z^1}^{j_1}\partial_{z^2}^{j_2},
    \qquad
    J!=j_1!j_2!.
\end{aligned}
    \label{eq:finite-dressing-contour-taylor}
\end{equation}
Since $z=-w$, the factor $z^J=(-1)^{|J|}w^J$ enters the contour weight, where $|J|=j_1+j_2$.
Using the graded symmetry of the contour operation and the fact that $\mathcal A_{m,\tau}$ is bosonic, we obtain\footnote{See also Appendix~A of \cite{Budzik:2023xbr} and Appendix~C of \cite{Bomans:2025klo}.}
\begin{equation}
    \mathscr D_{\mathcal A_{m,\tau},p}(F)
       =\sum_J\frac{(-1)^{|J|}}{J!}\,
         \partial^J\!\left(
            \mathscr D_{F,p_J}(\mathcal A_{m,\tau})
         \right),
    \qquad
    p_J(w)=w^Jp(-w).
    \label{eq:finite-dressing-contour-exchange}
\end{equation}

To derive the graded Leibniz rule for the contour action on a quantum product $A\circ B$, we temporarily separate the insertions as $A(y)$ and $B(0)$ and take the constant term in $y$ at the end, as in Section~\ref{ssec:quantum-corrected-product}.
At fixed $y$, we deform the contour of $F$ into a sum of two contours, one around each insertion.
On the contour around $A(y)$, the coordinate centred at $A$ is $u=w-y$, so the weight is $p_J(u+y)$.
The OPE of the resulting contour output at $y$ with $B(0)$ is regular in $y$ in cohomology.
Thus only the term $p_J(u)$ in the expansion of the weight contributes to the constant term in $y$, giving $\mathscr D_{F,p_J}(A)\circ B$.
On the contour around $B(0)$, the weight is already $p_J(w)$, and taking the constant term gives the second contribution.
Together we obtain
\begin{equation}
    \mathscr D_{F,p_J}(A\circ B)
       =\mathscr D_{F,p_J}(A)\circ B
        +(-1)^{(|F|+1)|A|}A\circ\mathscr D_{F,p_J}(B).
    \label{eq:finite-dressing-contour-leibniz}
\end{equation}
This rule extends immediately to inverse powers of $\Delta_\tau$ by applying it to $\Delta_\tau\circ\Delta_\tau^{-1}=1$.

We can now substitute the factorization \eqref{eq:finite-dressing-graviton-factorization} into the right-hand side of \eqref{eq:finite-dressing-contour-exchange}.
For each product $A\circ B$ in the factorization, the graded Leibniz rule gives, up to the indicated sign,
\begin{equation}
    \partial^J\!\left(\mathscr D_{F,p_J}(A)\circ B\right)
    \qquad\text{and}\qquad
    \partial^J\!\left(A\circ\mathscr D_{F,p_J}(B)\right).
    \label{eq:finite-dressing-surrounding-product}
\end{equation}
In the first product $B$ lies outside the contour, and in the second $A$ does.
After distributing the derivatives, this outside factor or one of its holomorphic derivatives therefore appears in every term as a multi-graviton of positive grading.
The factor multiplying it is closed, since it is obtained from the closed contour output by holomorphic differentiation, possibly of order zero.

To determine the grading of the remaining class, we use the grading formula derived in \eqref{eq-app-contour-weight}.
For a homogeneous polynomial $h$, it reads
\begin{equation}
    W\!\left(\mathscr D_{X,h}(Y)\right)
       =W(X)+W(Y)-2-\deg h.
    \label{eq:contour-output-weight}
\end{equation}
Since $\deg p_J=|J|+1$, the contour acting on $A$ has output grading $W(F)+W(A)-3-|J|$ before the derivatives act.
A non-zero output must have non-negative grading, and $W(A)\leq 2$, so only $|J|\leq W(F)-1$ can contribute.
The same bound holds when the contour acts on $B$.
In either case, adding the grading of the outside factor and the $|J|$ derivatives gives each surviving term total grading $W(F)+W(A)+W(B)-3=W(F)$, as expected since $s$ preserves the grading.
Now, write a term with $B$ outside the contour as $C\circ F'$, where $C$ is $B$ or one of its derivatives and $F'$ is the closed class multiplying it.
Since holomorphic derivatives raise the grading of $B$, we have
\begin{equation}
    W(F')=W(F)-W(C)\leq W(F)-W(B)<W(F).
    \label{eq:finite-dressing-lower-weight}
\end{equation}
The same inequality holds with $A$ in place of $B$ for the other term.
Thus $sF$ is a finite sum of multi-graviton factors multiplying closed classes of strictly smaller grading.

The anti-commutator \eqref{eq:finite-dressing-supercharge-ward} transfers this reduction from $sF$ to $F$ itself.
In $q(sF)$ the graded Leibniz rule lets $q$ act on either factor.
The supercharge $q$ preserves the grading and acts within the protected graviton multiplets.
It also annihilates $\Delta_\tau$, since $q\mathscr X_j^1=0$ by \eqref{eq-app-cartan-actions}.
Thus the outside factor remains a multi-graviton whenever the term is non-zero.
For $s(qF)$ the same contour argument applies directly, since $qF$ is closed and has grading $W(F)$ whenever it is non-zero.
Taken together, this gives
\begin{equation}
    W(F)F=q(sF)+s(qF)=\sum_b C_b\circ F_b,
    \qquad
    W(C_b)>0,
    \qquad
    W(F_b)<W(F),
    \label{eq:finite-dressing-reconstruction}
\end{equation}
where each $C_b$ is a multi-graviton expression with inverse powers of $\Delta_\tau$ allowed, and each $F_b$ is closed.
Since $\Delta_\tau$ has grading zero, clearing any denominator of $F_b$ leaves its grading strictly below $W(F)$.
The induction hypothesis therefore gives a multi-graviton expression for each $F_b$ with the allowed denominators, and division by $W(F)>0$ gives one for $F$.

\subsubsection{Clearing the denominators}\label{sssec:clearing-denoms}

We thus obtain a rational multi-graviton representative for each closed multi-trace operator $F_\tau$,
\begin{equation}
    [F_\tau]_{\mathcal Q}
       =(\Delta_\tau^{-1})^{\circ a}\circ[M_\tau]_{\mathcal Q}\,,
    \label{eq:finite-dressing-rational-representative}
\end{equation}
where $a\geq0$ is chosen so that $\Delta_\tau^{\circ a}$ is a common denominator and $M_\tau$ is a multi-graviton without denominators.

Multiplying by $\Delta_\tau^{\circ a}$ clears this common denominator, but the resulting equality of classes still holds in the cohomology with inverse powers of $\Delta_\tau$ allowed.
Thus the operator whose $\mathcal Q$-variation gives $\Delta_\tau^{\circ a}\circ F_\tau-M_\tau$ may itself have a discriminant denominator.
Equivalently, a class that vanishes after allowing inverse powers of $\Delta_\tau$ is annihilated in the original cohomology by some power $\Delta_\tau^{\circ b}$.
Applying this to the difference gives the relation in the original complex
\begin{equation}
    \Delta_\tau^{\circ(a+b)}\circ F_\tau
      -\Delta_\tau^{\circ b}\circ M_\tau=\mathcal Q H_\tau\,,
    \label{eq:finite-dressing-rational}
\end{equation}
where $H_\tau$ is a multi-trace operator without denominators.
This gives \eqref{eq:finite-dressing-result} with $k=a+b$ and $G_\tau=\Delta_\tau^{\circ b}\circ M_\tau$.

We next use this identity to define Cartan restriction at finite coupling and show that it vanishes on lifting targets.

\subsection{Quantum Cartan restriction and lifting targets}\label{ssec:finite-coupling-gravitons}

Our aim in this section is to show that, at any fixed finite coupling $\tau$, every lifting target in the multi-trace sector is non-Coulomb.
This result requires no assumptions about the behaviour of the lifting pair at weak coupling.

Classically, we restrict an operator to the Cartan by setting its off-diagonal letters to zero.
Since $\rho_C Q_0=0$, any two representatives of the same class have the same restriction, so it makes sense to call the class itself Coulomb or non-Coulomb.
At finite coupling, however, it is not clear that applying the same substitution to a renormalized expression gives $\rho_C(\mathcal Q_\tau H_\tau)=0$ for every $H_\tau$.\footnote{Already at one loop, $Q_1\Tr(\psi_1\phi^1)$ is a non-zero multiple of $\Tr(\lambda_+\lambda_-)$ \cite{Budzik:2025zvu}, which has non-zero Cartan restriction.
In Section~\ref{ssec:coulomb-targets}, however, we showed that $\rho_C d_1=0$ for the differential induced by $Q_1$ on $Q_0$-cohomology.
That result applies only to $Q_0$-closed inputs, and $\Tr(\psi_1\phi^1)$ is not $Q_0$-closed.}
To extend this distinction to quantum cohomology, we use the quantum Cartan description of multi-gravitons developed in Section~\ref{ssec:finite-dressing} to construct a Cartan restriction at finite coupling.
In Section~\ref{sssec:cartan-restr}, we show that this restriction depends only on the $\mathcal Q_\tau$-cohomology class, so every lifting target has the same restriction as the zero operator and is therefore non-Coulomb.
In Section~\ref{ssec:weak-coupling-targets}, we apply this result to the lifting families of Section~\ref{ssec:nonperturbative-lifting-problem}.
Under the continuity assumptions stated there, we show that the classical limit of the target also has vanishing ordinary Cartan restriction.
This extends the perturbative result of Section~\ref{ssec:coulomb-targets} to non-perturbative lifting pairs.

To construct the restriction at fixed $\tau$, we use the quantum Cartan variables of Section~\ref{sssec:qcv}, where we adjoined the individual quantum eigenvalues $\mathscr X_j^1$ of $\Phi$ and allowed inverse powers of the discriminant $\Delta_\tau$ of its characteristic polynomial.
In this extended ring, \eqref{eq:exact-scalar-matching} gives the cohomology class of a polarized scalar graviton by evaluating its classical Cartan formula on the quantum Cartan variables.
Acting on both sides with supercharges and holomorphic derivatives gives the corresponding formula for each graviton descendant, as in \eqref{eq:finite-dressing-triangular-graviton} for $(\mathcal G_{d,Y})_\tau$.

For a chosen multi-graviton expression $G_\tau$, let $P_G$ be its polynomial in the classical Cartan letters, obtained by combining the Cartan formulas of its single-graviton factors using ordinary graded multiplication and keeping all coefficients at their values at $\tau$.
By the matching above, evaluating $P_G$ on the quantum Cartan variables with the quantum product gives $[G_\tau]_{\mathcal Q}$ in the extended ring.
We now propose to reverse this assignment and define the Cartan restriction of the quantum class $[G_\tau]_{\mathcal Q}$ to be $P_G$.
This requires showing that the class determines the polynomial uniquely.
Since any two multi-graviton representatives of the same class differ by an exact multi-graviton, it suffices to show that every exact multi-graviton has zero Cartan polynomial.

To extend this prescription from multi-gravitons to an arbitrary $\mathcal Q_\tau$-closed multi-trace operator $F_\tau$, we use the dressing identity \eqref{eq:finite-dressing-result}.
For some $k\geq0$ and some multi-graviton $G_\tau$, it gives
\begin{equation}
    \Delta_\tau^{\circ k}\circ F_\tau
       =G_\tau+\mathcal Q_\tau H_\tau\,.
    \label{eq:finite-coupling-target-dressing}
\end{equation}
After allowing inverse powers of $\Delta_\tau$, associativity of the quantum product gives
\begin{equation}
    [F_\tau]_{\mathcal Q}
       =(\Delta_\tau^{-1})^{\circ k}\circ[G_\tau]_{\mathcal Q}\,.
\end{equation}
This suggests taking $P_G/P_{\Delta_\tau}^{\,k}$ as the Cartan restriction of $[F_\tau]_{\mathcal Q}$, where $P_{\Delta_\tau}$ is the ordinary discriminant polynomial in the eigenvalues of $\Phi$.
Evaluating this ratio on the quantum Cartan variables recovers the class on the left.

For a lifting target $F_\tau$, the dressed multi-graviton $G_\tau$ is itself exact, since
\begin{equation}
    [G_\tau]_{\mathcal Q}
       =[\Delta_\tau]_{\mathcal Q}^{\circ k}
          \circ[F_\tau]_{\mathcal Q}=0\,.
    \label{eq:finite-coupling-exact-dressed-target}
\end{equation}
For its Cartan restriction to vanish, it therefore suffices to establish the same implication required for uniqueness above,
\begin{equation}
    [G_\tau]_{\mathcal Q}=0
       \quad\Longrightarrow\quad P_G=0.
    \label{eq:exact-multigraviton-cartan-vanishing}
\end{equation}
To prove this implication, we construct contour operations in Section~\ref{sssec:contour-constr} that differentiate with respect to the Cartan letters of positive grading.
In Section~\ref{sssec:inj-cartan}, we use them to show that a non-zero Cartan polynomial cannot evaluate to the zero class.
If it did, successive derivatives would yield a non-zero function of the eigenvalues of $\Phi=\phi^1$ alone whose quantum evaluation still represented the zero class.
This function is non-zero at generic vacuum eigenvalues, whereas an exact operator has vanishing expectation value in every supersymmetric vacuum.

\subsubsection{Contour construction}\label{sssec:contour-constr}

Write $\xi$ for the collection of eigenvalues $\xi_j^1$ of $\Phi=\phi^1$ and $Y_i$ for the independent Cartan letters of positive grading $w_i\equiv W(Y_i)>0$.
The index $i$ specifies the field, its Cartan component and any holomorphic derivatives, so the $Y_i$ also include derivatives of $\Phi$.
For the gaugino we retain only the symmetrized derivatives of \eqref{eq:generating-fields}, in accordance with the abelian gaugino equation \eqref{eq-app-abelian-gaugino}.
As in Section \ref{ssec:finite-dressing}, we denote the quantum counterparts of $\xi$ and $Y_i$ by $\mathscr{X}^1$ and $\mathscr Y_i$, respectively.
In the cohomology where we constructed the quantum Cartan variables by allowing inverse powers of $\Delta_\tau$, the relation between $P_G$ and $[G_\tau]_{\mathcal Q}$ explained at the start of this section reads
\begin{equation}
    [G_\tau]_{\mathcal Q}=P_G(\mathscr{X}^1,\mathscr Y)\,,
    \label{eq:quantum-cartan-polynomial}
\end{equation}
where the products on the right are quantum products.

Fix a Cartan letter $Y_i$ of grading $v>0$.
We seek a linear combination of the contour operations \eqref{eq:descendant-contour-operation} that acts on the quantum expression as differentiation of the underlying Cartan polynomial,
\begin{equation}
    \mathscr D_i^{(v)}P(\mathscr{X}^1,\mathscr Y)
       =\frac{\partial P}{\partial Y_i}(\mathscr{X}^1,\mathscr Y),
    \label{eq:finite-coupling-contour-derivatives}
\end{equation}
whenever all letters in $P$ have grading at most $v$, since letters of higher grading could contribute additional terms to the contour action.
On the right, we differentiate before substituting the quantum variables, using a left Grassmann derivative when $Y_i$ is fermionic.
By the graded Leibniz rule \eqref{eq:finite-dressing-contour-leibniz}, it suffices to find an operation that sends $\mathscr Y_i$ to one and annihilates the scalar coefficients and every other letter of grading at most $v$.

We use protected single gravitons as contour insertions because they are gauge invariant and their action on other protected gravitons can be determined from protected correlation functions.
Each trace in a graviton sums over Cartan components, so to isolate the component specified by $i$ we combine contours of different trace lengths, as in the mixed-trace reconstruction \eqref{eq:quantum-scalar-mixed-traces}.
Since it suffices to distinguish the components at generic eigenvalues of $\Phi$, we allow the coefficients to lie in the field $K=\mathbb C(\xi)$ of rational functions in the independent eigenvalues.
For $r\in K$, we write $r(\mathscr X^1)$ for its evaluation on the quantum eigenvalues using the quantum product.

We thus seek an operation of the form
\begin{equation}
    \mathscr D_i^{(v)}(F)
       =\sum_A b_{iA}(\mathscr X^1)\circ
          \mathscr D_{\mathcal G_{A,\tau},p_A}(F),
    \qquad
    \deg p_A=W(\mathcal G_{A,\tau})+v-2,
    \label{eq:finite-coupling-detector-contours}
\end{equation}
where each contour integrates the one-form descendant of a protected single graviton $\mathcal G_{A,\tau}$ with homogeneous holomorphic weight $p_A$.
The coefficient $b_{iA}(\mathscr X^1)$ multiplies the contour output and has grading zero.
By \eqref{eq:contour-output-weight}, the indicated degree of $p_A$ makes each term lower the grading by $v$.
Since the cohomology has non-negative grading, the operation automatically annihilates the scalar coefficients and all letters of grading below $v$,
\begin{equation}
    \mathscr D_i^{(v)}r(\mathscr X^1)=0
       \quad (r\in K),
    \qquad
    \mathscr D_i^{(v)}\mathscr Y_j=0
       \quad\text{if }W(\mathscr Y_j)<v.
    \label{eq:detectors-fix-scalar-coefficients}
\end{equation}
It remains to choose the contours and their coefficients so that $\mathscr D_i^{(v)}\mathscr Y_j=\delta_{ij}$ on the independent letters of grading $v$.
To see why this choice can be made in the free theory, we first express the contour action on protected gravitons in terms of their protected two- and three-point functions.

\subsubsection*{Action on protected gravitons}

To determine how $\mathscr D_i^{(v)}$ acts on the Cartan components of a letter $Y$ of grading $v$, we apply it to the protected gravitons $(\mathcal G_{d,Y})_\tau$ of \eqref{eq:finite-dressing-triangular-graviton}.
The contour annihilates the coefficients depending only on $\mathscr X^1$, since they have grading zero.
It also annihilates every positive-grading letter in $R_{d,Y}$, since each has grading below $v$.
The graded Leibniz rule therefore gives
\begin{equation}
    \mathscr D_i^{(v)}\bigl((\mathcal G_{d,Y})_\tau\bigr)
       =\sum_j(\mathscr X_j^1)^{d-1}\mathscr D_i^{(v)}\mathscr Y_j.
    \label{eq:finite-coupling-graviton-letter-reduction}
\end{equation}
Varying the trace length $d$ gives the same invertible system as in \eqref{eq:quantum-scalar-mixed-traces}, so the contour outputs on these gravitons determine its action on each independent component $\mathscr Y_j$.

Consider a single contour $\mathscr D_{\mathcal G_{A,\tau},p_A}$ before multiplying its output by $b_{iA}(\mathscr X^1)$.
As in \eqref{eq:descendant-contour-operation}, it integrates the one-form descendant $\mathcal G_{A,\tau}^{(1)}$ with weight $p_A$ over a sphere surrounding $(\mathcal G_{d,Y})_\tau(0)$.
By our choice of $\deg p_A$, the contour action on $(\mathcal G_{d,Y})_\tau$ gives a local operator of grading zero, whose class we can thus expand in a basis of half-BPS multi-trace scalars $\mathcal O_{\alpha,\tau}$ built from $\Phi$.
We use the inverse scalar two-point matrix in the conformal vacuum to define the dual insertions, so that
$\langle(\mathcal O^\alpha_\tau)^\dagger(\infty)\mathcal O_{\beta,\tau}(0)\rangle_{\tau}=\delta^\alpha{}_\beta$.
Since the half-BPS scalar states are annihilated by $\mathcal Q_\tau^\dagger$, their radial pairings vanish on exact terms.
The coefficient of $\mathcal O_{\alpha,\tau}$ in the contour output is therefore
\begin{equation}
    \int_{S^3}\Omega\wedge p_A(z)\,
       \left\langle
          (\mathcal O^\alpha_\tau)^\dagger(\infty)
          \mathcal G_{A,\tau}^{(1)}(z)
          (\mathcal G_{d,Y})_\tau(0)
       \right\rangle_{\tau}.
    \label{eq:protected-three-point}
\end{equation}
We can compute the coefficient in \eqref{eq:protected-three-point} by free Wick contractions.
Indeed, the two- and three-point functions of the half-BPS primaries are protected, and superconformal Ward identities determine the separated-point correlators of their descendants \cite{Baggio:2012rr,Eden:1999gh}.
We identify the scalar primaries by their Cartan polynomials in Coulomb vacua, as in Section~\ref{sssec:qcv}, and use the same supersymmetry transformations to construct their descendants.
Combining the coefficients obtained by free Wick contractions with the classical Cartan polynomials of the scalar basis elements gives the free contour output as a polynomial in $\xi$.
Replacing $\xi$ by $\mathscr X^1$ then gives the corresponding contour output at finite coupling.\footnote{An overall change of scalar normalization between the free and interacting theories does not affect our construction.
As we explain below, the free contour action contracts precisely one pair of letters, leaving a scalar operator of degree $d_A+d-2$.
Since the insertion at infinity is dual to the scalar basis, a rescaling of the elementary scalars by $c_\tau$ contributes an overall factor $c_\tau^{d_A+d}/c_\tau^{d_A+d-2}=c_\tau^2$.
This factor is independent of the graviton at the origin and can therefore be absorbed into $b_{iA}$.}

\subsubsection*{Free-theory pairings}

To evaluate the Wick contractions in \eqref{eq:protected-three-point}, we use \eqref{eq:finite-dressing-descent} to write the insertion on the sphere as $\mathcal G_{A,\tau}^{(1)}=i\,d\bar z^{\dot\alpha}\bar Q_{4\dot\alpha}\mathcal G_{A,\tau}$.
In the free theory, $\bar Q_{4\dot\alpha}$ acts linearly on the elementary fields, as summarized in \eqref{eq-app-free-descent-actions}.
By the graded Leibniz rule, each term in the descendant therefore contains a single transformed letter.
For example, acting on $\phi^m=\Phi^{4m}$ gives a multiple of the barred fermion $\bar\Psi^m_{\dot\alpha}$.
Its free propagator with $\psi_n=-i\Psi_{n+}$ is proportional to $\delta^m_n$, so this transformed letter can contract with a $\psi_m$ in the graviton at the origin.

The original BPS letters have vanishing free propagators with one another at separated points \cite{Budzik:2023xbr,Budzik:2025zvu}. 
Thus every contraction between the two gravitons must involve the transformed letter.
We sum over its possible partners at the origin, but once it has been paired, all remaining letters are original BPS letters and no further contraction can join the two traces.
Terms with no contraction are regular as the sphere shrinks to the origin and give zero upon integration.

The contour weight selects an output of grading zero, so every uncontracted letter in a contributing term must be an undifferentiated $\Phi$.
We can evaluate the resulting scalar polynomial by setting $\Phi=\operatorname{diag}(\xi)$.
In each trace, the contracted letter is then multiplied only by diagonal matrices, so only its diagonal entries contribute.
The calculation thus reduces to a pairing of two Cartan letters, weighted by the remaining powers of $\xi$.

For individual Cartan letters $X$ and $Y$, we write this pairing as
\begin{equation}
    C_p(X,Y)
       =\int_{S_r^3}\Omega\wedge p(z)\,
          \bigl\langle X^{(1)}(z)Y(0)\bigr\rangle_{\mathrm{free}}.
    \label{eq:free-letter-contour-pairing}
\end{equation}
Up to non-zero normalization factors, the elementary pairings are \cite{Budzik:2023xbr,Budzik:2025zvu}
\begin{equation}
\begin{aligned}
    C_p(\phi^m,\psi_n)
       &=C_p(\psi_n,\phi^m)=\delta^m_n p(0),\\
    C_p(f,\lambda_{\dot\alpha})
       &=-C_p(\lambda_{\dot\alpha},f)
         =\partial_{\dot\alpha}p(0).
\end{aligned}
    \label{eq:finite-coupling-elementary-pairings}
\end{equation}
A holomorphic derivative on the letter at the origin gives $C_p(X,\partial_{\dot\alpha}Y)=C_{\partial_{\dot\alpha}p}(X,Y)$, and repeated application gives the pairing for higher derivatives.

In the free theory, we select the field and holomorphic derivative in $Y_i$ by choosing its partner $X$ in \eqref{eq:finite-coupling-elementary-pairings} and the contour weight $p$.
To select its Cartan component, we vary the trace length $d$ of the graviton on the surrounding sphere.
With $X$ and $p$ fixed, it is this trace length that distinguishes the contours labelled by $A$ in \eqref{eq:finite-coupling-detector-contours}.

For $X$ of positive grading, we use the free graviton in \eqref{eq:finite-dressing-triangular-graviton} whose term linear in $X$ is $\Tr(\Phi^{d_A-1}X)$, where $d_A$ is the trace length on the sphere.
As above, only this term contributes at grading zero, since a single contraction leaves at least one positive-grading letter in every term of the remainder.
The output of contour $A$ on a letter $Y_k$ of grading $v$ is therefore
\begin{equation}
    c_{Ak}(\xi)=\sum_j(\xi_j^1)^{d_A-1}\,C_{p_A}(X_j,Y_k)\,.
    \label{eq:free-contour-letter-coefficients}
\end{equation}
Here $C_{p_A}(X_j,Y_k)$ pairs the two contracting letters, including their Cartan components, while the uncontracted scalars in the trace supply the factor $(\xi_j^1)^{d_A-1}$.
When the letter at the origin is $\psi_1$ or one of its holomorphic derivatives, its partner is $\Phi$, so we use $\Tr\Phi^{d_A}$ on the sphere.
The factor then becomes $d_A(\xi_j^1)^{d_A-1}$ because any of the $d_A$ scalars can contract.

By the graded Leibniz rule, $c_{Ak}(\xi)$ is the coefficient of $\partial/\partial Y_k$ in the action of contour $A$ on polynomials whose letters have grading at most $v$.
To retain only $\partial/\partial Y_i$, we choose the coefficients $b_{iA}(\xi)$ so that $\sum_A b_{iA}(\xi)c_{Ak}(\xi)=\delta_{ik}$.
Varying the trace length $d_A$ gives an invertible system on the independent Cartan components at distinct eigenvalues, just as in \eqref{eq:quantum-scalar-mixed-traces}.
The resulting free contour thus satisfies
\begin{equation}
    \mathscr D_{i,\mathrm{free}}^{(v)}Y_k=\delta_{ik},
    \qquad W(Y_k)=v\,.
    \label{eq:finite-coupling-normalized-free-pairings}
\end{equation}

\subsubsection*{Action on quantum Cartan letters}

We use the same combination of contours at finite coupling, replacing the gravitons on the sphere by their protected counterparts $\mathcal G_{A,\tau}$ and evaluating the coefficients $b_{iA}(\xi)$ on the quantum eigenvalues $\mathscr X^1$.
To determine its action on the individual quantum Cartan letters, we apply this fixed contour to the protected gravitons $(\mathcal G_{d,Y})_\tau$ at the origin.
For each $d$, the protected three-point functions give the free contour output with $\xi$ replaced by $\mathscr X^1$.

The graviton at the origin contains a known linear combination of the Cartan components of $Y$, together with lower-grading terms that the contour annihilates.
Varying its trace length $d$ gives enough independent combinations to determine the contour action on each component through \eqref{eq:finite-coupling-graviton-letter-reduction}.
Since the outputs agree with the free derivative for every $d$, the unique solution is
\begin{equation}
    \mathscr D_i^{(v)}\mathscr Y_k=\delta_{ik},
    \qquad W(\mathscr Y_k)=v\,.
    \label{eq:finite-coupling-weight-pairings}
\end{equation}
Since the contour annihilates the scalar coefficients and all letters of lower grading, the graded Leibniz rule gives the differentiation formula \eqref{eq:finite-coupling-contour-derivatives} for every Cartan polynomial $P$ whose letters have grading at most $v$.
Acting with the contour on the quantum evaluation of $P$ therefore gives the quantum evaluation of $\partial P/\partial Y_i$.

\subsubsection{	Cartan polynomials of exact multi-gravitons}\label{sssec:inj-cartan}

Suppose, for contradiction, that $P(\xi,Y)$ is a non-zero polynomial in the independent positive-grading Cartan letters $Y_i$, with coefficients in $K=\mathbb C(\xi)$, whose quantum evaluation vanishes in cohomology,
\begin{equation}
    P(\mathscr{X}^1,\mathscr Y)=0\,.
    \label{eq:finite-coupling-putative-relation}
\end{equation}
Since each quantum Cartan variable has the same grading as its classical counterpart, the terms of each grading must vanish separately in cohomology.
We may therefore take $P$ to be homogeneous of grading $w$.

If $w>0$, choose a letter $Y_i$ of largest grading $v$ among those on which $P$ depends.
This choice ensures that every letter in $P$ has grading at most $v$, so the contour constructed above acts on $P$ by differentiation with respect to $Y_i$.
Since the contour acts on cohomology, applying it to \eqref{eq:finite-coupling-putative-relation} gives
\begin{equation}
    0=\mathscr D_i^{(v)}P(\mathscr{X}^1,\mathscr Y)
      =\frac{\partial P}{\partial Y_i}(\mathscr{X}^1,\mathscr Y)\,.
    \label{eq:finite-coupling-smaller-relation}
\end{equation}
The derivative is a non-zero polynomial because $P$ depends on $Y_i$.
We have thus obtained another non-zero polynomial whose quantum evaluation vanishes, now of grading $w-v$.

Repeating this step strictly lowers the grading until we reach a relation $r(\mathscr X^1)=0$ for some non-zero rational function $r(\xi)$ of the independent eigenvalues of $\Phi$ alone.
Choose generic vacuum eigenvalues $\xi$ for which $r(\xi)\ne0$ and all denominators in the relation are non-zero.
In this vacuum the protected scalar traces take their classical values, so choosing the corresponding ordering of the quantum eigenvalues gives $r(\mathscr X^1)$ the value $r(\xi)\ne0$, contradicting the relation.
Thus a Cartan polynomial whose quantum evaluation vanishes in cohomology must itself be zero.
In particular, if $G_\tau$ is an exact multi-graviton, then $P_G(\mathscr X^1,\mathscr Y)=0$ by \eqref{eq:quantum-cartan-polynomial}, and hence $P_G=0$ as claimed in \eqref{eq:exact-multigraviton-cartan-vanishing}.

\subsubsection{Cartan restriction on cohomology}
\label{sssec:cartan-restr}

We have shown that every exact multi-graviton has zero Cartan polynomial.
We now use this result to show that the proposed Cartan restriction of a closed multi-trace operator $F_\tau$ depends only on its cohomology class.
Choose a dressing as in \eqref{eq:finite-coupling-target-dressing}, so that $\Delta_\tau^{\circ k}\circ F_\tau$ is cohomologous to a multi-graviton $G_\tau$, and set
\begin{equation}
    \rho_{C,\tau}(F_\tau)
       \coloneqq\frac{P_G}{P_{\Delta_\tau}^{\,k}}\,.
    \label{eq:finite-coupling-cartan-restriction}
\end{equation}
Here $P_{\Delta_\tau}=\rho_C(\Delta)$ is the ordinary discriminant polynomial in the eigenvalues of $\Phi$.
Although we used the larger field $K$ to construct the contours, the restriction itself requires only inverse powers of $P_{\Delta_\tau}$.

To see that the restriction depends only on the cohomology class, let $F_\tau$ and $F'_\tau$ represent the same class and choose dressings with exponents $k$ and $\ell$ and multi-gravitons $G_\tau$ and $G'_\tau$, respectively.
At the common dressing power $k+\ell$, both $\Delta_\tau^{\circ\ell}\circ G_\tau$ and $\Delta_\tau^{\circ k}\circ G'_\tau$ represent the class of $\Delta_\tau^{\circ(k+\ell)}\circ F_\tau$.
Their difference is an exact multi-graviton, so its Cartan polynomial vanishes,
\begin{equation}
    P_{\Delta_\tau}^{\,\ell}P_G
       -P_{\Delta_\tau}^{\,k}P_{G'}=0\,.
    \label{eq:finite-coupling-restriction-independence}
\end{equation}
Dividing by $P_{\Delta_\tau}^{\,k+\ell}$ shows that $\rho_{C,\tau}(F_\tau)=\rho_{C,\tau}(F'_\tau)$ independently of the chosen dressings, as desired.
For a multi-graviton we may take $k=0$, so its restriction is its Cartan polynomial.
In particular, a multi-graviton with non-zero Cartan polynomial represents a non-zero class at that coupling.

The restriction also respects the quantum product.
For closed operators $A$ and $B$, choose multi-gravitons $G_A$ and $G_B$ representing the classes of $\Delta_\tau^{\circ k}\circ A$ and $\Delta_\tau^{\circ\ell}\circ B$, respectively.
Since $\Delta_\tau$ is even and the quantum product is associative and graded commutative in cohomology, $G_A\circ G_B$ represents the class of $\Delta_\tau^{\circ(k+\ell)}\circ(A\circ B)$.
Its Cartan polynomial is $P_{G_A}P_{G_B}$ by definition, giving
\begin{equation}
    \rho_{C,\tau}(A\circ B)
       =\frac{P_{G_A}P_{G_B}}{P_{\Delta_\tau}^{\,k+\ell}}
       =\rho_{C,\tau}(A)\rho_{C,\tau}(B)\,.
    \label{eq:finite-coupling-cartan-product}
\end{equation}
We can now also extend the classical characterization of non-Coulomb classes recalled at the end of Section~\ref{ssec:gravitons-and-cartan} to finite coupling.
Namely, a class is non-Coulomb precisely when dressing it with a sufficiently high power of the discriminant makes it exact,
\begin{equation}
    \rho_{C,\tau}(F_\tau)=0
    \quad\Longleftrightarrow\quad
    [\Delta_\tau^{\circ k}\circ F_\tau]_{\mathcal Q}=0
    \quad\text{for some }k\geq0\,.
    \label{eq:quantum-non-coulomb-characterization}
\end{equation}
Indeed, if $\rho_{C,\tau}(F_\tau)=0$, the Cartan polynomial $P_G$ of its dressed multi-graviton vanishes.
Evaluating $P_G$ on the quantum Cartan variables shows that $G_\tau$, and hence $F_\tau$, represents the zero class once we allow division by $\Delta_\tau$.
Clearing denominators as in Section~\ref{sssec:clearing-denoms} then gives the required exact dressing of $F_\tau$.
Conversely, if some dressing is exact, multiplicativity gives $P_{\Delta_\tau}^{\,k}\rho_{C,\tau}(F_\tau)=0$ and hence $\rho_{C,\tau}(F_\tau)=0$.

For a lifting target $F_\tau$, we may take $k=0$ in \eqref{eq:quantum-non-coulomb-characterization}, since $F_\tau$ is itself exact.
We therefore obtain
\begin{equation}
    \rho_{C,\tau}(F_\tau)=0\,.
    \label{eq:finite-coupling-target-cartan-vanishing}
\end{equation}
Thus every lifting target is non-Coulomb wherever it is exact, in particular along the weak-coupling family \eqref{eq:nonperturbative-lifting-family} for all sufficiently small $s>0$.

\subsubsection{Classical limit of lifting targets}
\label{ssec:weak-coupling-targets}

Let $T_s$ be the target of a lifting family as in Section~\ref{ssec:nonperturbative-lifting-problem}, with classical limit $T_0$.
We would now like to show that its ordinary Cartan restriction also vanishes, $\rho_C(T_0)=0$.
For this purpose, we follow the construction of the rational multi-graviton representative of $T_s$ as $s\to0$.
In addition to the assumption on radial inner products in Section~\ref{ssec:nonperturbative-lifting-problem}, we assume that the sphere products, symmetry generators and normalized contour operations used in Section~\ref{ssec:finite-dressing} approach their classical actions on the families of representatives encountered in the reduction.
In particular, the contour in \eqref{eq:finite-dressing-conformal-contour} is understood to include the normalization $\nu_{\tau(s)}$ fixed by \eqref{eq-app-current-modes}.

We take the grading $w=2J_L^3+q_2+q_3$ of $T_s$ to be fixed along the family.
Here we use the expression for $W$ in terms of conserved charges in \eqref{eq:finite-dressing-weight}, since the lifting target need no longer saturate the BPS bound at non-zero coupling.
At $w=0$, the classical cohomology is spanned by protected scalars built from $\Phi$.
Their harmonic continuations are orthogonal to the exact target $T_s$ for all sufficiently small $s>0$.
By continuity, $T_0$ is orthogonal to every such scalar, so its classical class has to vanish in this case.

For $w>0$, we apply the reduction of Section~\ref{sssec:rational-mg-reps} to the chosen representative $T_s$.
Although $T_s$ is exact for $s>0$, we retain the expressions obtained at each step so that we can follow their classical limits.
The first step gives
\begin{equation}
    [T_s]_{\mathcal Q_s}
       =\frac1w\sum_b [C_{b,s}\circ T_{b,s}]_{\mathcal Q_s},
    \qquad W(T_{b,s})<w,
    \label{eq:weak-coupling-cartan-reduction}
\end{equation}
after allowing inverse powers of $\Delta_{\tau(s)}$.
Here $C_{b,s}$ is a multi-graviton factor and $T_{b,s}$ is a closed factor of strictly lower grading.
Repeating the reduction on the closed factors reaches the scalar sector in at most $w$ steps.

To compare the rational multi-graviton representatives of $T_s$ as $s\to0$, we choose a common power of the discriminant as their denominator.
This is possible because the bounds on the reduction in Section~\ref{sssec:rational-mg-reps} depend only on the initial grading $w$ and are therefore independent of $s$.
We thus obtain representatives $M_s/\Delta_{\tau(s)}^{\circ a}$, where $M_s$ is a multi-graviton and $a$ is fixed throughout the family.
The corresponding Cartan restriction is $P_{M_s}/\rho_C(\Delta)^a$, so we only need to follow the numerator as $s\to0$.

The reduction expresses $M_s$ as a linear combination of a fixed finite set of graviton products.
At the last step, each remaining grading-zero factor is a linear combination of products of protected traces of $\Phi$.
We choose these trace products to remain linearly independent in the classical limit.
Their coefficients are determined by radial pairings as in \eqref{eq:protected-three-point} and therefore approach their classical values by continuity.
Since the graviton products themselves also have classical limits, we obtain $M_s\to M_0$ and hence $P_{M_s}\to P_{M_0}$.

By assumption, each step of the reduction approaches its classical counterpart.
Applying the same reduction directly to $T_0$ therefore gives $M_0/\Delta^a$ as a representative of its classical class after allowing division by $\Delta$.
For all sufficiently small $s>0$, the Cartan restriction of $T_s$ vanishes because $T_s$ is exact.
Taking the limit at distinct eigenvalues of $\Phi$, we thus obtain
\begin{equation}
    \rho_C(T_0)
       =\frac{P_{M_0}}{\rho_C(\Delta)^a}
       =\lim_{s\to0^+}\frac{P_{M_s}}{\rho_C(\Delta)^a}
       =0\,.
    \label{eq:nonperturbative-classical-target-vanishing}
\end{equation}
Since $\rho_C(T_0)$ is a polynomial in the classical Cartan letters, its vanishing at generic eigenvalues of $\Phi$ implies that it vanishes identically.
Thus, under the stated continuity assumptions, the classical limit of a lifting target is non-Coulomb even when the lifting is non-perturbative.

\section{Discussion and applications}\label{sec:discussion}

We have derived restrictions on both members of a lifting pair in the $1/16$-BPS multi-trace sector of four-dimensional $\mathcal N=4$ SYM with classical gauge group.
Using the quantum product, we constructed a closed continuation of every classical multi-graviton at finite coupling.
In Section~\ref{ssec:multi-graviton-sources}, we chose the lifting source orthogonal to all closed states and used continuity of the radial inner product to show that its classical limit must be fortuitous.

To constrain lifting targets, we constructed quantum Cartan variables from protected gravitons, extending our classical construction in \cite{Kibe:2026qid} to finite coupling.
These variables reveal a factorization of certain single gravitons: once we allow inverse powers of the quantum discriminant $\Delta_\tau$, we can express such a graviton in cohomology as a sum of quantum products of multi-graviton factors of lower grading.
This factorization was the key step in extending the classical dressing identity of \cite{Kibe:2026qid} to finite coupling.
Namely, we showed that at any fixed finite coupling $\tau$, every $\mathcal Q_\tau$-closed multi-trace operator $F_\tau$ satisfies
\begin{equation}
    \Delta_\tau^{\circ k}\circ F_\tau
       =G_\tau+\mathcal Q_\tau H_\tau\,,
    \tag{\ref{eq:finite-dressing-result}}
\end{equation}
for some integer $k\geq0$ and some multi-graviton $G_\tau$.
Thus, after dressing, we can use a multi-graviton to describe the class of any closed multi-trace operator.

Using the dressing identity, we constructed a quantum Cartan restriction that, just as in the classical theory, depends only on the cohomology class and respects the product in cohomology.
For a multi-graviton, it gives its Cartan polynomial, so the closed continuation of a Coulomb-visible multi-graviton represents a non-zero class at every finite coupling.
Since a lifting target is exact, its quantum Cartan restriction vanishes at any finite coupling at which it lifts.
This conclusion is independent of whether the lifting pair admits a classical limit.

For lifting families approaching weak coupling, the continuity assumptions of Section~\ref{ssec:weak-coupling-targets} further imply that the classical limit of the target has vanishing ordinary Cartan restriction.
Thus the restrictions established in perturbation theory in \cite{Kibe:2026qid,Li:2026eub} also apply to the classical limits of non-perturbative lifting pairs.
In particular, the source must be fortuitous and the target non-Coulomb.

These restrictions allow us to use classical cohomology computations to rule out non-perturbative lifting near weak coupling, even when classes with the required partner charges exist.
For example, if the sector with the charges of an incoming source contains only monotones, there is no fortuitous class that could lift into the class under consideration.
Similarly, if every non-zero class with the charges of an outgoing target has non-zero Cartan restriction, there is no non-Coulomb class into which it could lift.
We illustrate the usefulness of these observations with two examples.

\subsection{Non-perturbative protection of two BMN states}

The threshold fortuitous class in the $SU(2)$ BMN sector \cite{Chang:2022mjp,Choi:2022caq,Kim:2026rnx} survives to all orders in perturbation theory, as shown in Section~2.3.1 of \cite{Li:2026eub}.
The same work also gives a conditional argument for its protection against instanton corrections in Section~10.
Here we use our general restrictions to establish non-perturbative protection near weak coupling of both this class and a non-Coulomb monotone in the $SU(3)$ BMN sector.

In both examples, we assume that if the state lifts near weak coupling, we can follow both the state and its lifting partner to non-zero classes in the classical cohomology.
We also make the continuity assumptions on the radial inner product and the dressing construction discussed in Sections~\ref{ssec:nonperturbative-lifting-problem} and~\ref{ssec:weak-coupling-targets}.
As we have shown, under these assumptions the classical limit of the source must be fortuitous and that of the target non-Coulomb.
We can therefore test for lifting in either direction by examining the classical cohomology in the appropriate charge sectors.

We first identify which classical charge sectors can contain a lifting partner.
In a lifting family $\mathcal Q_s F_s=\eta(s)T_s$, the target differs from the source by the spin and $R$-charges of a single supercharge.
Specifically, $\mathcal Q_s$ raises each $q_i$ by $\tfrac12$, lowers $J_L^3$ by $\tfrac12$, and is a singlet under both $SU(3)_R$ flavour and dotted $SU(2)_R$ spin.
Both classical limits represent BPS classes, so their classical energies are fixed by $E_0=2J_L^3+q_1+q_2+q_3$.
It follows that $E_0(T)-E_0(F)=\tfrac12$.
At finite coupling the individual energies can receive corrections, but their difference remains $\tfrac12$ by the exact superconformal relation $[D_s,\mathcal Q_s]=\tfrac12\mathcal Q_s$.
We may therefore use $E_0$ to identify the classical partner sector.
The search must include all letters compatible with these charges, including derivatives and gauginos when allowed.

The $SU(2)$ threshold is a fermionic flavour and dotted-spin singlet with classical charges
\begin{equation}
    (E_0,q_1,q_2,q_3,J_L^3,J_R^3)=\left(\frac{19}{2},\frac32,\frac32,\frac32,\frac52,0\right).
    \label{eq:su2-threshold-classical-charges}
\end{equation}
A lifting partner must therefore be a bosonic singlet.
An incoming source must have classical charges $(9,1,1,1,3,0)$, while an outgoing target must have classical charges $(10,2,2,2,2,0)$.
Both partner sectors lie at level $2(E_0+J_L^3)=24$.
The classical cohomology computation of Section~4.3 of \cite{Chang:2022mjp} finds only one fortuitous class at this level, namely the threshold itself.
The incoming sector at $E_0=9$ therefore contains only monotones, excluding the threshold as a lifting target.

We can also determine the kernel of Cartan restriction at this level.
The full classical cohomology has dimension $35076$ \cite{Chang:2022mjp}, while the Cartan polynomials of multi-gravitons span a space of dimension at least $35075$.\footnote{Following the eigenvalue counting of Section~2 of \cite{Choi:2023znd}, we generate the Cartan polynomials of the quadratic single gravitons in \eqref{eq:single-graviton-representatives} and their products, including gauginos and holomorphic derivatives.
At level~24, their coefficient matrix in the basis of Cartan monomials has rank $35075$ over $\mathbb F_{10007}$, giving a lower bound on its rank over $\mathbb C$.}
The threshold itself has vanishing Cartan restriction, since its representative contains seven letters \cite{Choi:2022caq} and the $SU(2)$ Weyl reflection reverses the sign of every Cartan letter.
It therefore spans the entire kernel at level~24.
In particular, every non-zero class in the outgoing sector at $E_0=10$ has non-zero Cartan restriction, excluding the threshold as a lifting source.
Under the stated assumptions, the threshold is thus protected against non-perturbative lifting near weak coupling.

For BMN monotones, a further selection rule already excludes perturbative lifting.
Their protection at the first quantum order was established in \cite{Kibe:2026qid}, and the all-order grading of \cite{Li:2026eub} excludes every BMN class as a perturbative lifting target.
To recall the argument, let $N_X$ count the occurrences of a letter or derivative $X$ in a monomial and define
\begin{equation}
\begin{aligned}
    \mathbf n&=(n_+,n_-,n_1,n_2,n_3),\\
    n_+&=N_{D_{\dot1}}+N_{\lambda_{\dot1}},
    \qquad n_-=N_{D_{\dot2}}+N_{\lambda_{\dot2}},\\
    n_i&=N_{\phi^i}+\sum_{j\ne i}N_{\psi_j}+N_f,
    \qquad i=1,2,3.
\end{aligned}
    \label{eq:perturbative-five-grading}
\end{equation}
All five entries are non-negative, and BMN operators have $n_+=n_-=0$.
For $\ell\geq1$, the holomorphic twist calculation of \cite{Li:2026eub} gives the following shift of this grading by the correction $Q_\ell$ and the induced differential $d_\ell$ (see their Appendix~A.2),
\begin{equation}
    \Delta\mathbf n(Q_\ell)=\Delta\mathbf n(d_\ell)=\ell(1,1,-1,-1,-1).
    \label{eq:perturbative-supercharge-grading}
\end{equation}
A source lifting into a BMN target would therefore require $n_+=n_-=-\ell$.
Thus no non-zero BMN class can lift by becoming $\mathcal Q$-exact at any order in perturbation theory.
For BMN monotones, the closed continuations of \eqref{eq:exact-multi-graviton-completion} also exclude lifting as sources.
Thus all BMN monotones are perturbatively protected, including those with vanishing Cartan restriction.

For non-perturbative lifting there is no loop order $\ell$ to which we can apply \eqref{eq:perturbative-supercharge-grading}.
We can nevertheless exclude such lifting for the fermionic non-Coulomb monotone in the $SU(3)$ BMN sector constructed recently in \cite{Kim:2026bhc}.
This class is a flavour and dotted-spin singlet with classical charges
\begin{equation}
    (E_0,q_1,q_2,q_3,J_L^3,J_R^3)=\left(\frac{21}{2},\frac52,\frac52,\frac52,\frac32,0\right).
    \label{eq:su3-monotone-classical-charges}
\end{equation}
Its closed multi-graviton continuation excludes it as a lifting source.
Since its Cartan restriction vanishes, we must still check whether a fortuitous class can lift into it.

A source lifting into the $SU(3)$ monotone would have to be a bosonic singlet with classical charges $(10,2,2,2,2,0)$.
In the full-letter $SU(3)$ census of \cite{Li:2026eub} (see their Section~2.3.1), these charges correspond to level $2(E_0+J_L^3)=24$.
The census finds no fortuitous class at lower levels, and the only fortuitous primary at level~24 has classical energy $E_0=21/2$.
Its descendants have classical energy at least $21/2$, so the incoming sector at $E_0=10$ contains only monotones.
Since a lifting source must have a fortuitous classical limit by Section~\ref{ssec:multi-graviton-sources}, this excludes the $SU(3)$ monotone as a lifting target and establishes its non-perturbative protection near weak coupling, again under the stated assumptions.

For either example, protection extends to every finite coupling if the normalized continuation satisfies the real-analyticity assumption of \eqref{eq:analytic-bps-continuation}.
The $SU(3)$ example leaves open whether all non-Coulomb BMN monotones are protected against non-perturbative lifting.
Their closed continuations exclude them as sources, so the remaining question is whether a fortuitous class can lift into any of them.

\subsection{Scalar dressings and descendants}

The finite-coupling dressing identity \eqref{eq:finite-dressing-result} bounds the power of the discriminant needed to dress a descendant in terms of the power needed for the original class, extending the classical result of \cite{Kibe:2026qid}.
Suppose that $\Delta_\tau^{\circ k}\circ F_\tau$ is cohomologous to a multi-graviton $G_\tau$.
Let $\mathcal D_\tau$ be one of the Poincar\'e supercharges in the commutant of $\mathcal Q_\tau$ that generate the graviton descendants.
As in Section~\ref{ssec:finite-dressing}, $\mathcal D_\tau$ acts on cohomology, obeys the graded Leibniz rule for the quantum product and preserves the multi-graviton algebra.
Applying $\mathcal D_\tau$ to the dressing identity gives one term in which it acts on $F_\tau$ and another in which it acts on $\Delta_\tau^{\circ k}$.
Multiplying by one further power of $\Delta_\tau$ lets us replace $\Delta_\tau^{\circ k}\circ F_\tau$ by $G_\tau$ in the second term, giving
\begin{equation}
    \bigl[\Delta_\tau^{\circ(k+1)}\circ\mathcal D_\tau F_\tau\bigr]_{\mathcal Q}
       =\bigl[\Delta_\tau\circ\mathcal D_\tau G_\tau
          -k(\mathcal D_\tau\Delta_\tau)\circ G_\tau\bigr]_{\mathcal Q}.
    \label{eq:finite-coupling-descendant-dressing}
\end{equation}
Since both terms on the right are multi-gravitons, multiplying the descendant $\mathcal D_\tau F_\tau$ by at most $k+1$ powers of $\Delta_\tau$ gives a class with a multi-graviton representative.
If $\mathcal D_\tau$ annihilates $\Delta_\tau$ in cohomology, the original $k$ powers already suffice.
Iterating the argument gives a bound of $k+n$ powers after $n$ supercharge actions.

For a fixed class or any fixed descendant, repeated dressing by $\Delta_\tau$ can therefore produce only finitely many classes outside the multi-graviton sector.
Once a dressed class lies in that sector, every higher dressing does too, since $\Delta_\tau$ is itself a multi-graviton.
Under the proposed black-hole interpretation of fortuitous states \cite{Chang:2024zqi}, this gives a partial no-hair result for dressing by the scalar discriminant at finite coupling.

The quantum Cartan restriction allows us to say more about the fate of these dressed classes.
For a Coulomb-visible class, multiplicativity ensures that every dressing remains non-zero in cohomology, so sufficiently high dressings give non-zero multi-graviton classes.
For a non-Coulomb class, \eqref{eq:quantum-non-coulomb-characterization} implies that all sufficiently high dressings are exact.
A related classical result was obtained in \cite{Choi:2023znd}, where multiplying the $SU(2)$ BMN threshold class by a scalar bilinear $\Tr(\phi^m\phi^n)$ gives a $Q_0$-exact operator.

It remains to determine the smallest dressing power for a given class and to bound it in terms of the charges and the gauge-group rank.
It would also be interesting to determine which other graviton dressings eventually give multi-graviton classes and which can support infinite towers outside the multi-graviton sector, as in \cite{deMelloKoch:2024pcs}.

\begin{acknowledgments}
TK is supported by a Simons Foundation fellowship through the Targeted Grant to Instituto Balseiro. KM is supported by the South African Research Chairs Initiative of the Department of Science, Technology, and Innovation and the National Research Foundation Grant 78554. 
SvL acknowledges support from the National Research Foundation of South Africa (NRF) through the Research Development Grants for Y-Rated Researchers programme (Grant No. CSRP250405308980). 
Any opinion, finding, conclusion or recommendation expressed in this publication is that of the authors, and the NRF accepts no liability in this regard.

During the preparation of this manuscript, the authors used LLMs to explore proof directions, to assist with editing, and to refine technical arguments.
An LLM completed the first correct proofs of the statements in
Sections~\ref{ssec:coulomb-targets}, \ref{ssec:finite-dressing}
and~\ref{ssec:finite-coupling-gravitons}, but their initial presentation was very opaque.
The present exposition using the scalar discriminant was devised by the authors, and an LLM subsequently assisted in completing and improving the technical details of this argument.

\end{acknowledgments}

\begin{appendix}

\section{Superconformal symmetry on \texorpdfstring{$\mathcal Q$}{Q}-cohomology}\label{app-superconformal-actions}

We collect the superconformal transformations used in Sections~\ref{ssec:finite-dressing} and~\ref{ssec:finite-coupling-gravitons}.
We explain how the anticommutator of the Poincar\'e and conformal supercharges $q$ and $s$ gives the grading $W$ on cohomology and how $s$ acts through contour integrals of two grading-three gravitons.
We use the elementary letters of \eqref{eq:physical-letters} and the conventions of Section~\ref{ssec:classical-complex}, following \cite{Grant:2008sk,Chang:2013fba}.

\subsection{\texorpdfstring{$W$}{W}-grading as an anti-commutator}\label{app-grading-supercharges}

The subalgebra of $\mathfrak{psu}(2,2|4)$ commuting with both $\mathcal Q=Q_-^4$ and its radial adjoint $\mathcal Q^\dagger$ acts on $\mathcal Q$-cohomology as $\mathfrak{psu}(1,2|3)$ \cite{Kinney:2005ej}.
Its fermionic generators are the Poincar\'e supercharges $Q_+^m$ and $\bar Q_{m\dot\alpha}$ and their conformal partners, with $m=1,2,3$.
We denote the actions of $iQ_+^m$, $\bar Q_{m\dot\alpha}$ and $\bar S^{m\dot\alpha}=(\bar Q_{m\dot\alpha})^\dagger$ on cohomology by $\mathsf Q^m$, $\overline{\mathsf Q}_{m\dot\alpha}$ and $\overline{\mathsf S}^{m\dot\alpha}$, respectively.
With $\{Q^a_\alpha,\bar Q_{b\dot\beta}\}=\delta_b^aP_{\alpha\dot\beta}$ and $P_{+\dot\alpha}=-i\partial_{\dot\alpha}$, these conventions give
\begin{equation}
    \{\mathsf Q^m,\mathsf Q^n\}=0,
    \qquad
    \{\overline{\mathsf Q}_{m\dot\alpha},
       \overline{\mathsf Q}_{n\dot\beta}\}=0,
    \qquad
    \{\mathsf Q^m,\overline{\mathsf Q}_{n\dot\alpha}\}
       =\delta_n^m\partial_{\dot\alpha}.
    \label{eq-app-poincare-algebra}
\end{equation}

To express the grading $W=E-q_1$ as an anti-commutator of two supercharges, we choose a combination for which the dotted-spin contributions cancel and the $R$-symmetry contributions add up to $-q_1$.
We normalize the traceless $SU(4)_R$ generators by
\begin{equation}
    [R^a{}_b,Q^c_\alpha]
       =\delta_b^cQ^a_\alpha-\tfrac14\delta_b^aQ^c_\alpha.
    \label{eq-app-r-normalization}
\end{equation}
Writing $R_a=R^a{}_a$ with no sum on $a$, the convention $\phi^m=\Phi^{4m}$ gives $q_m=R_m+R_4$, or equivalently
\begin{equation}
\begin{aligned}
    R_1&=\tfrac12(q_1-q_2-q_3), & R_2&=\tfrac12(-q_1+q_2-q_3),\\
    R_3&=\tfrac12(-q_1-q_2+q_3), & R_4&=\tfrac12(q_1+q_2+q_3).
\end{aligned}
    \label{eq-app-r-cartan}
\end{equation}
In the radial normalization of the superconformal algebra \cite{Kinney:2005ej}, we have
\begin{equation}
    \{\bar Q_{a\dot\alpha},\bar S^{b\dot\beta}\}
      =\delta_a^b\left(
          \tfrac12\delta_{\dot\alpha}^{\dot\beta}E
          +\bar J_{\dot\alpha}{}^{\dot\beta}\right)
       +\delta_{\dot\alpha}^{\dot\beta}R^b{}_a.
    \label{eq-app-barred-qs}
\end{equation}
Here $\bar J_{\dot\alpha}{}^{\dot\beta}$ has diagonal entries $J_R^3$ and $-J_R^3$.

Since $R_2+R_3=-q_1$, we choose flavours $2$ and $3$ with opposite dotted spins and set
\begin{equation}
    q=\overline{\mathsf Q}_{2\dot1}
       +\overline{\mathsf Q}_{3\dot2},
    \qquad
    s=\overline{\mathsf S}^{2\dot1}
       +\overline{\mathsf S}^{3\dot2}.
    \label{eq-app-q-and-s}
\end{equation}
The mixed anticommutators vanish because both indices differ.
The two diagonal terms are
\begin{equation}
\begin{aligned}
    \{\overline{\mathsf Q}_{2\dot1},
       \overline{\mathsf S}^{2\dot1}\}
       &=\tfrac12E+J_R^3+R_2,\\
    \{\overline{\mathsf Q}_{3\dot2},
       \overline{\mathsf S}^{3\dot2}\}
       &=\tfrac12E-J_R^3+R_3.
\end{aligned}
    \label{eq-app-diagonal-qs}
\end{equation}
Adding them gives
\begin{equation}
    \{q,s\}=E+R_2+R_3=E-q_1.
    \label{eq-app-qs-energy}
\end{equation}
On $\mathcal Q$-cohomology, we thus recover the grading introduced in \eqref{eq:finite-dressing-weight},
\begin{equation}
    \{q,s\}=E-q_1=2J_L^3+q_2+q_3=W,
    \label{eq-app-qs-grading}
\end{equation}
where we used saturation of the BPS bound \eqref{eq:bps-bound}.
The barred Poincar\'e supercharges anti-commute among themselves, as do their conformal partners.
Hence $q^2=s^2=0$ and both commute with $W$.
For a homogeneous class $F$ of positive grading, this gives the starting point of the induction in Section~\ref{sssec:rational-mg-reps},
\begin{equation}
    F=\frac{q(sF)+s(qF)}{W(F)}.
    \label{eq-app-grading-reconstruction}
\end{equation}

\subsection{Action on the quantum Cartan variables}\label{app-cartan-supercharges}

We first recall the classical supersymmetry transformations of the scalars $\phi^n=\Phi^{4n}$.
Up to overall normalization factors, these can be found, \textit{e.g.}, in Appendix A of \cite{Grant:2008sk} and \cite{Choi:2023znd},
\begin{equation}
    [Q_+^m,\phi^n]\propto\epsilon^{mnp}\psi_p,
    \qquad
    [\bar Q_{m\dot\alpha},\phi^n]\propto
       \delta_m^n\lambda_{\dot\alpha}.
    \label{eq-app-classical-scalar-transformations}
\end{equation}
In Section~\ref{sssec:qcv}, we used the corresponding shortening conditions of the polarized scalar gravitons to define the fermionic quantum Cartan variables.
We now derive their remaining transformations from the Poincar\'e supersymmetry algebra \eqref{eq-app-poincare-algebra}.

Our starting point is \eqref{eq:coordinate-shortening},
\begin{equation}
    \mathsf Q^m\mathscr X^n=\epsilon^{mnp}\widehat\psi_p,
    \qquad
    \overline{\mathsf Q}_{m\dot\alpha}\mathscr X^n
       =\delta_m^n\widehat\lambda_{\dot\alpha}.
    \tag{\ref{eq:coordinate-shortening}}
\end{equation}
The anticommutation of the $\mathsf Q^m$ implies that $\mathsf Q^m\widehat\psi_n$ vanishes for $m\ne n$ and that its three diagonal components are equal.
We denote their common value by $\widehat f$.
Nilpotency then gives $\mathsf Q^m\widehat f=0$.
Similarly, the anticommutation of the barred supercharges gives $\overline{\mathsf Q}_{m\dot\alpha}\widehat\lambda_{\dot\beta}=0$.

Applying the mixed anticommutator to $\mathscr X^n$ gives
\begin{equation}
    \delta_r^n\mathsf Q^m\widehat\lambda_{\dot\alpha}
       +\epsilon^{mnp}\overline{\mathsf Q}_{r\dot\alpha}\widehat\psi_p
       =\delta_r^m\partial_{\dot\alpha}\mathscr X^n.
    \label{eq-app-mixed-scalar-action}
\end{equation}
Taking $m=n=r$ gives $\mathsf Q^m\widehat\lambda_{\dot\alpha}=\partial_{\dot\alpha}\mathscr X^m$.
Substituting this back into \eqref{eq-app-mixed-scalar-action} yields
\begin{equation}
    \epsilon^{mnp}\overline{\mathsf Q}_{r\dot\alpha}\widehat\psi_p
       =\delta_r^m\partial_{\dot\alpha}\mathscr X^n
        -\delta_r^n\partial_{\dot\alpha}\mathscr X^m,
    \label{eq-app-barred-fermion-action}
\end{equation}
which fixes the barred action on $\widehat\psi_p$.
Finally, acting with $\overline{\mathsf Q}_{m\dot\alpha}$ on $\widehat f=\mathsf Q^m\widehat\psi_m$ at fixed $m$ gives $\overline{\mathsf Q}_{m\dot\alpha}\widehat f=\partial_{\dot\alpha}\widehat\psi_m$.

Collecting these results, we obtain
\begin{equation}
\begin{array}{c|cc}
    &\mathsf Q^m&\overline{\mathsf Q}_{m\dot\alpha}\\[2pt]
    \hline
    \mathscr X^n
       &\epsilon^{mnp}\widehat\psi_p
       &\delta_m^n\widehat\lambda_{\dot\alpha}\\[2pt]
    \widehat\psi_n
       &\delta_n^m\widehat f
       &-\epsilon_{mnp}\partial_{\dot\alpha}\mathscr X^p\\[2pt]
    \widehat\lambda_{\dot\beta}
       &\partial_{\dot\beta}\mathscr X^m
       &0\\[2pt]
    \widehat f
       &0
       &\partial_{\dot\alpha}\widehat\psi_m
\end{array}.
    \label{eq-app-cartan-actions}
\end{equation}
The supercharges commute with holomorphic derivatives and obey the graded Leibniz rule for the quantum product.
In particular, the first row gives $q\mathscr X^1=0$ for the supercharge in \eqref{eq-app-q-and-s}, so $q$ also annihilates $\Delta_\tau$ and its inverse.

Applying the mixed anticommutator to $\widehat\lambda_{\dot\beta}$ further gives
\begin{equation}
    \partial_{\dot\alpha}\widehat\lambda_{\dot\beta}
       =\partial_{\dot\beta}\widehat\lambda_{\dot\alpha}.
    \label{eq-app-abelian-gaugino}
\end{equation}
This is the abelian form of the gaugino equation in \eqref{eq:gaugino-eom} and explains why we retain only symmetrized derivatives of $\widehat\lambda$.

We fix the relative normalization of the quantum and classical Cartan letters by requiring the transformations in \eqref{eq-app-cartan-actions} to agree with the classical Cartan transformations.
The latter follow by restricting the elementary field transformations to the Cartan, where all commutator terms vanish (see Appendix~A of \cite{Grant:2008sk} and Appendix~A of \cite{Choi:2023znd}).
With this identification, the same supersymmetry transformations generate the classical and quantum Cartan expressions of the graviton descendants.

\subsection{Descent and contour actions}\label{app-contour-descent}

The supercharge used for descent is $\bar Q_{4\dot\alpha}$.
Unlike the three barred supercharges in \eqref{eq-app-poincare-algebra}, it generates an anti-holomorphic translation when paired with $\mathcal Q$,
\begin{equation}
    \{\mathcal Q,\bar Q_{4\dot\alpha}\}
       =P_{-\dot\alpha}
       =-i\partial_{\bar z^{\dot\alpha}}.
    \label{eq-app-antiholomorphic-translation}
\end{equation}
Following the holomorphic descent construction of \cite{Budzik:2023xbr}, we define the first and second descendants of a $\mathcal Q$-closed local operator $A$ by
\begin{equation}
\begin{aligned}
    A^{(1)}
       &=i\,d\bar z^{\dot\alpha}\bar Q_{4\dot\alpha}A,\\
    A^{(2)}
       &=\tfrac12d\bar z^{\dot\alpha}\wedge d\bar z^{\dot\beta}
          \bar Q_{4\dot\alpha}\bar Q_{4\dot\beta}A.
\end{aligned}
    \label{eq-app-descendants}
\end{equation}
In the total grading, exterior one-forms anticommute with odd supercharges.
Moving $\mathcal Q$ past the forms and using \eqref{eq-app-antiholomorphic-translation} gives
\begin{equation}
    \mathcal Q A^{(1)}=-\bar\partial A,
    \qquad
    \mathcal Q A^{(2)}=-\bar\partial A^{(1)}.
    \label{eq-app-descent-equations}
\end{equation}
Recall that the contour action of $A$ on a closed operator $F$ is defined by
\begin{equation}
    \mathscr D_{A,p}(F)
       =\int_{S^3}\Omega\wedge p(z)\,A^{(1)}(z)F(0),
    \qquad
    \Omega=dz^1\wedge dz^2,
    \tag{\ref{eq:descendant-contour-operation}}
\end{equation}
where $p$ is a holomorphic polynomial and the sphere surrounds the origin.
The two descent equations ensure that this action is well defined on cohomology and independent of the radius, as explained in Section~\ref{sssec:rational-mg-reps}.

To determine the grading of the contour output, suppose that $p$ is homogeneous of degree $d$.
The action of $\bar Q_{4\dot\alpha}$ raises the dimension of $A$ by $\tfrac12$ and lowers its $q_1$ charge by $\tfrac12$.
The three differentials in $\Omega\wedge A^{(1)}$ and the polynomial weight $p$ together lower the dimension by $3+d$.
The contour output therefore has charges
\begin{equation}
\begin{aligned}
    E\bigl(\mathscr D_{A,p}(F)\bigr)
       &=E(A)+E(F)-\tfrac52-d,\\
    q_1\bigl(\mathscr D_{A,p}(F)\bigr)
       &=q_1(A)+q_1(F)-\tfrac12.
\end{aligned}
    \label{eq-app-contour-charges}
\end{equation}
Using $W=E-q_1$ on cohomology gives
\begin{equation}
    W\bigl(\mathscr D_{A,p}(F)\bigr)
       =W(A)+W(F)-2-d,
    \label{eq-app-contour-weight}
\end{equation}
which we use both in the induction of Section~\ref{sssec:rational-mg-reps} and in the construction of the differentiating contours of Section~\ref{sssec:contour-constr}.

For the latter construction, we also need the action of $\bar Q_{4\dot\alpha}$ on the elementary letters in the free theory.
Conjugating the transformations in Appendix~A of \cite{Grant:2008sk} gives, up to non-zero constants,
\begin{equation}
\begin{aligned}
    \bar Q_{4\dot\alpha}\phi^m
       &\ \propto\ \bar\Psi^m_{\dot\alpha},
    &\bar Q_{4\dot\alpha}\psi_m
       &\ \propto\ \partial_{\dot\alpha}\bar\phi_m,\\
    \bar Q_{4\dot\alpha}\lambda_{\dot\beta}
       &\ \propto\ \bar F_{\dot\alpha\dot\beta},
    &\bar Q_{4\dot\alpha}f
       &\ \propto\ \partial_{\dot\alpha}\Psi_{4+}.
\end{aligned}
    \label{eq-app-free-descent-actions}
\end{equation}
Here $\bar\phi_m=(\phi^m)^*$ and $\bar F_{\dot\alpha\dot\beta}$ is the anti-self-dual field strength.
The transformed fields in the first row contract with $\psi_n$ and $\phi^n$, respectively, and those in the second row with $f$ and $\lambda_{\dot\beta}$.
Since $\bar Q_{4\dot\alpha}$ commutes with ordinary derivatives in the free theory, these transformations also determine the pairings involving derivative letters.
The overall normalization of each pairing can be absorbed into the coefficient $b_{iA}$ in \eqref{eq:finite-coupling-detector-contours}.

\subsection{Conformal supercharges from gravitons}\label{app-conformal-currents}

Following Section~4.3 of \cite{Bomans:2025klo}, we explain how the conformal supercharge $s$ in \eqref{eq-app-q-and-s} is generated by the contour actions of two gravitons in the stress-tensor multiplet.
Starting with the protected scalar primaries $U^{mm}_\tau=(\Tr(\phi^m\phi^m))_\tau$ of this multiplet, we consider the two descendants introduced in Section~\ref{sssec:rational-mg-reps},
\begin{equation}
    \mathcal A_{2,\tau}=\tfrac12\mathsf Q^3\mathsf Q^1 U^{22}_\tau,
    \qquad
    \mathcal A_{3,\tau}=\tfrac12\mathsf Q^1\mathsf Q^2 U^{33}_\tau.
    \label{eq-app-current-definitions}
\end{equation}
To obtain their Cartan expressions, we use \eqref{eq:exact-scalar-matching} to write $U^{mm}_\tau=\sum_j(\mathscr X_j^m)^{\circ2}$ and apply the transformations in \eqref{eq-app-cartan-actions}.
For example, acting with $\mathsf Q^1$ on $\tfrac12(\mathscr X_j^2)^{\circ2}$ gives $\mathscr X_j^2\circ\widehat\psi_{3,j}$.
Acting next with $\mathsf Q^3$ gives the field-strength term $\mathscr X_j^2\circ\widehat f_j$ and the fermion bilinear $-\widehat\psi_{1,j}\circ\widehat\psi_{3,j}$.
Reordering the fermions and proceeding similarly for the second current gives
\begin{equation}
\begin{aligned}
    \mathcal A_{2,\tau}
       &=\sum_j\left(
           \mathscr X_j^2\circ\widehat f_j
           +\widehat\psi_{3,j}\circ\widehat\psi_{1,j}\right),\\
    \mathcal A_{3,\tau}
       &=\sum_j\left(
           \mathscr X_j^3\circ\widehat f_j
           +\widehat\psi_{1,j}\circ\widehat\psi_{2,j}\right).
\end{aligned}
    \label{eq-app-current-descendants}
\end{equation}
Each term is a product of a letter of grading one and a letter of grading two, which allows us to factorize these gravitons as explained in Section~\ref{sssec:rational-mg-reps}.

We now explain how the contour actions of these two gravitons generate the conformal supercharges entering $s$.
Comparing \eqref{eq-app-current-descendants} with the explicit currents of Section~4.3.1 of \cite{Bomans:2025klo}, we identify $\mathcal A_{2,\tau}$ and $\mathcal A_{3,\tau}$ with two components of the $SU(3)_R$ triplet $\widetilde G_m$ in the holomorphic twist of the stress-tensor multiplet.
The contour action of $\widetilde G_m$ with constant weight generates the Poincar\'e supercharge $\mathsf Q^m$, while a linear weight $z^{\dot\alpha}$ generates its superconformal counterpart $\overline{\mathsf S}^{m\dot\alpha}$.\footnote{In the description of Section~4.3 of \cite{Bomans:2025klo}, the contour action with weight $p(z)$ generates the vector field $p(z)\partial_{\theta^m}$, where $\theta^m$ is an odd superspace coordinate.
See also Section~4 of \cite{Saberi:2019fkq} for the classical Noether construction and the beginning of Section~5 of \cite{Bomans:2025klo} for the identification of the linear modes.}
The corresponding superconformal Ward identities hold for any closed local operator at the origin.

It remains to fix the relative normalization of the constant and linear contour actions.
For this purpose, we compare their commutators with holomorphic translations.
Translating the insertion at the origin by $y$ changes the linear weight to $z^{\dot\alpha}+y^{\dot\alpha}$ in coordinates centred at the translated insertion.
Differentiating with respect to $y^{\dot\beta}$ therefore relates the linear contour action to the constant one, in precisely the same way that the superconformal algebra relates $\overline{\mathsf S}^{m\dot\alpha}$ to $\mathsf Q^m$,
\begin{equation}
\begin{aligned}
    [\mathscr D_{\mathcal A_{m,\tau},z^{\dot\alpha}},\partial_{\dot\beta}]
       &=\delta_{\dot\beta}^{\dot\alpha}\mathscr D_{\mathcal A_{m,\tau},1},\\
    [\overline{\mathsf S}^{m\dot\alpha},\partial_{\dot\beta}]
       &=\delta_{\dot\beta}^{\dot\alpha}\mathsf Q^m.
\end{aligned}
    \label{eq-app-current-translation}
\end{equation}
The second relation follows by writing $\partial_{\dot\beta}=\{\mathsf Q^m,\overline{\mathsf Q}_{m\dot\beta}\}$ at fixed $m$ and using \eqref{eq-app-barred-qs}.
Thus, once we normalize the constant contour action to give $\mathsf Q^m$, the same normalization gives $\overline{\mathsf S}^{m\dot\alpha}$ for the linear weight.
By $SU(3)_R$ symmetry, this normalization is common to both flavours, so we have
\begin{equation}
    \mathsf Q^m=\nu_\tau\,\mathscr D_{\mathcal A_{m,\tau},1},
    \qquad
    \overline{\mathsf S}^{m\dot\alpha}
       =\nu_\tau\,\mathscr D_{\mathcal A_{m,\tau},z^{\dot\alpha}},
    \qquad m=2,3.
    \label{eq-app-current-modes}
\end{equation}
Substituting into \eqref{eq-app-q-and-s} gives the desired contour representation of $s$,
\begin{equation}
    sF=\nu_\tau\left(
        \mathscr D_{\mathcal A_{2,\tau},z^{\dot1}}(F)
       +\mathscr D_{\mathcal A_{3,\tau},z^{\dot2}}(F)
    \right).
    \label{eq-app-conformal-contour}
\end{equation}
As a check, since the currents have grading three and the weights are linear, \eqref{eq-app-contour-weight} gives $W(sF)=W(F)$, as required.

For completeness, we also determine the action of the conformal supercharges on the quantum Cartan variables.
Their contour realization \eqref{eq-app-current-modes} ensures that they obey the graded Leibniz rule \eqref{eq:finite-dressing-contour-leibniz}.
Since the protected scalar traces in \eqref{eq:quantum-scalar-power-sums} and \eqref{eq:quantum-scalar-mixed-traces} are superconformal primaries, they are annihilated by $\overline{\mathsf S}^{m\dot\alpha}$.
Acting with this supercharge on the power sums therefore gives a homogeneous linear system for its action on the $\mathscr X_j^1$.
Once we adjoin the individual eigenvalues and invert $\Delta_\tau$, this system is invertible, so $\overline{\mathsf S}^{m\dot\alpha}$ annihilates each $\mathscr X_j^1$.
The mixed-trace equations then give the same conclusion for $\mathscr X_j^2$ and $\mathscr X_j^3$.

Since $\{\overline{\mathsf S}^{m\dot\alpha},\mathsf Q^n\}=0$, it follows immediately that the conformal supercharges also annihilate $\widehat\psi_n$ and $\widehat f$.
For the gaugino $\widehat\lambda_{\dot\beta}=\overline{\mathsf Q}_{1\dot\beta}\mathscr X^1$, only the $R$-symmetry term in \eqref{eq-app-barred-qs} contributes for $m=2,3$.
Acting with $R^m{}_1$ on the power sums reproduces the mixed-trace equations, so $R^m{}_1\mathscr X^1=\mathscr X^m$.
Altogether, suppressing the Cartan index $j$ as before, we find
\begin{equation}
\begin{aligned}
    \overline{\mathsf S}^{m\dot\alpha}\mathscr X^n
       &=\overline{\mathsf S}^{m\dot\alpha}\widehat\psi_n
        =\overline{\mathsf S}^{m\dot\alpha}\widehat f=0,\\
    \overline{\mathsf S}^{m\dot\alpha}\widehat\lambda_{\dot\beta}
       &=\delta^{\dot\alpha}_{\dot\beta}\mathscr X^m,
       \qquad m=2,3.
\end{aligned}
    \label{eq-app-conformal-cartan}
\end{equation}
The commutator in \eqref{eq-app-current-translation} determines the action on all holomorphic derivatives.

\end{appendix}

\bibliographystyle{JHEP}
\bibliography{refs}

\end{document}